\documentclass[onecolumn,superscriptaddress,aps,pra]{revtex4-2}

\usepackage[T1]{fontenc}
\usepackage{graphicx}
\usepackage{amsmath}
\usepackage{amsthm}
\usepackage{amssymb}
\usepackage{dsfont}
\usepackage{array}
\usepackage{booktabs}
\usepackage{times}
\usepackage{color}
\usepackage{hyperref}

\newcommand{\bra}[1]{\left<#1\right|}
\newcommand{\ket}[1]{\left|#1\right>}
\newcommand{\abs}[1]{\left|#1\right|}
\newcommand{\norm}[1]{\left\lVert#1\right\rVert}

\newcommand{\ketbra}[2]{\ket{#1}\!\!\bra{#2}}
\newcommand{\tr}{\operatorname{Tr}}
\newcommand{\diag}{\operatorname{Diag}}
\newcommand{\Prob}{\mathbb{P}}
\newcommand{\Exp}{\mathbb{E}}
\newcommand{\bbC}{\mathbb{C}}
\newcommand{\bbF}{\mathbb{F}}
\newcommand{\eps}{\varepsilon}
\newcommand{\cH}{\mathcal{H}}
\newcommand{\cG}{\mathcal{G}}
\newcommand{\cT}{\mathcal{T}}
\newcommand{\TV}{\operatorname{TV}}
\newcommand{\Var}{\operatorname{Var}}
\newcommand{\Dkl}{D_{\mathrm{KL}}}
\newcommand{\Bell}{\mathrm{Bell}}
\newcommand{\LOCC}{\mathrm{LOCC}}

\newtheorem{theorem}{Theorem}
\newtheorem{proposition}{Proposition}
\newtheorem{lemma}{Lemma}
\newtheorem{corollary}{Corollary}

\begin{document}

\title{Sample Complexity of Distributed Quantum Verification With Noisy Entanglement}

\author{Kyoungho~Cho}
\affiliation{Institute for Convergence Research and Education in Advanced Technology, Yonsei University, Seoul 03722, Republic of Korea}
\affiliation{Department of Statistics and Data Science, Yonsei University, Seoul 03722, Republic of Korea}
\affiliation{Department of Quantum Information, Yonsei University, Incheon 21983, Republic of Korea}

\author{Minsu~Kim}
\affiliation{Institute for Convergence Research and Education in Advanced Technology, Yonsei University, Seoul 03722, Republic of Korea}
\affiliation{Department of Quantum Information, Yonsei University, Incheon 21983, Republic of Korea}

\author{Wooyeong~Song}
\affiliation{Quantum Network Research Center, Korea Institute of Science and Technology Information, Daejeon 34141, Korea}

\author{Ilkwon~Sohn}
\affiliation{Quantum Network Research Center, Korea Institute of Science and Technology Information, Daejeon 34141, Korea}

\author{Yongsoo~Hwang}
\affiliation{Electronics and Telecommunications Research Institute, Daejeon 34129, Korea}

\author{Jeongho Bang}\email{jbang@yonsei.ac.kr}
\affiliation{Institute for Convergence Research and Education in Advanced Technology, Yonsei University, Seoul 03722, Republic of Korea}
\affiliation{Department of Quantum Information, Yonsei University, Incheon 21983, Republic of Korea}
\date{\today}

\begin{abstract}
Quantum networks connect separate processors into larger computing platforms, but their usefulness also depends on efficiently verifying distributed outputs. Yet, complete knowledge of every individual link can still miss what makes verification efficient. We establish an excess-purity law for distinguishing symmetric and antisymmetric Werner states with calibrated Bell-diagonal resources and local Bell readout. Matching upper and lower bounds identify a single governing quantity: the purity of the entire block above its maximally mixed value. Whenever this excess is nonzero, its inverse determines the optimal fixed-error data-copy cost, even after optimizing all classical processing of the complete records. We further prove an exponential separation that no individual-link characterization can reveal. Two sources supply exactly the same maximally mixed pair states, yet their optimal costs under unrestricted local operations and classical communication grow exponentially or remain bounded as the registers grow. Independent uniform Bell errors give the former; one uniform error shared across the block gives the latter, achieved directly without entanglement distillation. Correlations can therefore remove an exponential repetition cost without improving a single link. These results provide a practical design principle: select and characterize whole resource blocks according to the information they preserve for the intended measurement, alongside supply and calibration costs. They point toward quantum computing networks whose resources and verification procedures are designed together.
\end{abstract}

\maketitle

%==============================================================================================================================
\section{Introduction}\label{sec:introduction}
%==============================================================================================================================

Quantum networks offer a route to larger quantum computing systems by connecting processors that operate at separate locations~\cite{Cacciapuoti2020}. Shared entanglement allows these processors to work together, but their usefulness also depends on whether their outputs can be checked reliably. Cross-platform verification addresses this need by comparing states prepared at different processors without reconstructing each state in full~\cite{Elben2020,Knorzer2023}. Entanglement-assisted protocols provide routes to such comparisons~\cite{Bennett1993,BowenBose2001,Clark2010,Pauwels2025,Zhu2025}, with Bell readout demonstrated in modular superconducting devices~\cite{Dalton2025}. Yet making a comparison possible does not ensure that its cost remains manageable as the system grows~\cite{Anshu2022,Arunachalam2025,Hinsche2025}. Expensive quantum outputs may have to be prepared repeatedly, making verification itself a barrier to scaling. When the shared entanglement is noisy, improving each link seems the natural remedy. This expectation, however, focuses on the quality of individual links, even though verification draws on the resources they supply together. Their collective usefulness may therefore hold possibilities that no assessment of separate links can reveal. Can quantum verification become efficient without improving a single link?

We make this question concrete through exchange symmetry, the distinction between the symmetric and antisymmetric sectors of two registers under their interchange. The expectation of the swap operator, which exchanges two registers, gives the overlap of independently prepared states. Exchange measurements thus support checks of output consistency or agreement with a reference, while correlated inputs make them a diagnostic of the joint state itself. Yet this usefulness brings a central difficulty into focus: the information concerns the registers jointly, even when the processors holding them can act only locally. The two extremal Werner states expose this difficulty particularly clearly. These states are uniformly mixed within the symmetric and antisymmetric exchange sectors~\cite{Werner1989}, so a central measurement distinguishes them perfectly from one copy. Without auxiliary entanglement, however, separated processors holding $r$-qubit registers require $O(2^r)$ copies to make the same distinction at fixed error under local operations and classical communication (LOCC), even with collective local processing~\cite{Terhal2001,DiVincenzo2002,MatthewsWinter2009}. A useful and simple diagnostic can therefore demand exponentially many repeated preparations solely because access is distributed. This is where the collective value of noisy resources becomes decisive: by keeping every auxiliary pair state fixed while changing correlations among the pairs, we can test whether efficient access to the same global information can be recovered without improving a single link.

Our approach follows the exchange information retained in the complete records of local Bell measurements. Each processor measures its data qubits together with its share of a noisy auxiliary block. For any calibrated Bell-diagonal block, we score each record by averaging its ideal exchange sign over the known error distribution, allowing arbitrary correlations without identifying the error in any individual run. This leads to our first main result, an excess-purity law. Whenever the block purity exceeds its maximally mixed value, the inverse of this excess determines the optimal fixed-error data-copy cost for this readout. Matching upper and lower bounds make the scaling both achievable and unavoidable under all classical processing of the full records, with constants independent of register size and resource distribution. The full distribution therefore determines how to decode, while a single property of the whole block determines how many records are needed. Alongside this law, secondly, we prove an exponential separation that no characterization of individual links can reveal. Two sources supply exactly the same maximally mixed state on every pair, yet their optimal costs are exponentially different even under unrestricted LOCC. Independent uniform Bell errors leave the block unable to assist, so verification requires exponentially many data copies. If instead one uniform error is shared across the block, every pair remains maximally mixed, but the optimal cost stays bounded as the registers grow. Direct Bell readout achieves this without distilling entanglement or identifying the shared error. Correlated errors and common-error Bell mixtures have previously been studied in communication and entanglement distillation~\cite{Macchiavello2002,Smolin2001,YangChen2004}. Here, their role is established through a sharp operational contrast. Correlations alone can remove an exponential repetition cost without improving a single link.

Our two main results described above also lead to broader verification guarantees and a tractable source model. Applying the same randomly chosen unitary to both registers preserves the exchange expectation and extends the purity law to arbitrary joint inputs, with matching estimation bounds. The achievable guarantee therefore also applies to comparing independently prepared processor outputs. To connect the correlation mechanism to a tractable source description, we further use a finite-memory model in which each pair's error depends only on the preceding error. This model interpolates between independent and common errors while allowing decoding with cost linear in the block length and calibration with polynomially many auxiliary pairs.

These results provide a design principle for distributed verification: assess the information supplied by a whole resource block together with the measurement that will use it. A pair-by-pair quality specification can miss the decisive resource, while reducing the classical record too early can discard information already acquired by the hardware. For example, two link services with the same individual pair states may support very different repetition budgets for the same distributed exchange measurement. Choosing resources for output comparison or source diagnostics should therefore combine measured correlations with delivery time, calibration effort, and local processing cost. Our resource accounting makes this comparison explicit and separates a saving in data copies from the cost of supplying the auxiliary blocks. The general purity law concerns the stated direct Bell readout; the uniform-error example additionally establishes a separation under unrestricted LOCC. Within this scope, the work gives a task-specific connection between network characterization and verification performance. It offers a basis for choosing both the supplied resource and the retained measurement record, and motivates analogous criteria for other observables in quantum networks and/or distributed quantum computing.

%==============================================================================================================================
\section{Verification Task and Resource Model}\label{sec:model}
%==============================================================================================================================

Consider two quantum processors, Alice and Bob, operating in separate laboratories. A source repeatedly prepares the same joint quantum state and sends one register, a collection of data qubits, to each processor. Their task is to learn a property of the joint state while the data remain at separate nodes. Each processor can perform local operations and measurements, and the two processors can exchange classical outcomes. A network can also supply auxiliary qubit pairs shared between them to assist the measurement. These pairs are separate from the data whose property is being tested. Fig.~\ref{fig:protocol} illustrates this arrangement of separated data registers, shared auxiliary pairs, and classical measurement records. Each repetition uses an independent preparation of the whole two-register input. Here, one data copy means one complete joint input rather than one qubit, and repeated copies arise from repeated preparation not from cloning an unknown state.

The property of interest is exchange symmetry. Exchanging the two registers leaves a symmetric state vector unchanged and multiplies an antisymmetric vector by a minus sign. We ask which of these sectors the input occupies when it is promised to lie entirely in one sector, or, more generally, what its populations in the two sectors are. Under the sector promise, a central instrument that jointly measures both registers can identify the sector from a single copy. When the registers remain separated, local observations can require many independent preparations to reveal the same information reliably. Here, the practical issue is how much noisy auxiliary pairs can reduce this repetition cost.

\subsection{Inputs and objective} %------------------------------------------------------------------------------------------------------------------------

We formalise this setting by describing one preparation of the data by a joint density operator $\hat{\rho}$ on Alice's register $A$ and Bob's register $B$. Each register contains $r\ge1$ qubits, so $\cH_A=\cH_B=\bbC^d$ with $d=2^r$. For computational-basis labels $i,j\in\{0,\ldots,d-1\}$, the exchange operator acts jointly on these registers as
\begin{eqnarray}
\hat{S}\ket{i}_A\ket{j}_B=\ket{j}_A\ket{i}_B.
\label{eq:swap}
\end{eqnarray}
It is Hermitian and unitary, with eigenvalues $+1$ and $-1$ for the symmetric and antisymmetric sectors, respectively. The corresponding spectral projectors are
\begin{eqnarray}
\hat{\Pi}_s=\frac{\hat{\mathds{1}}+s\hat{S}}{2}, \quad \left(s \in \{+1,-1\} \right).
\label{eq:sectors}
\end{eqnarray}
The quantity to be inferred is the exchange expectation
\begin{eqnarray}
\theta(\hat{\rho})=\tr(\hat{S}\hat{\rho})\in[-1,1].
\label{eq:theta}
\end{eqnarray}
The two sector populations are $(1+\theta)/2$ and $(1-\theta)/2$. Thus, estimating a single observable determines how the input is distributed between the exchange sectors.

For the sector-discrimination task, we impose a precise promise on the input: it is one of two states that are uniformly mixed within opposite exchange sectors. The two hypotheses have equal prior probabilities and are
\begin{eqnarray}
\hat{\rho}_s=\frac{\hat{\mathds{1}}+s\hat{S}}{d(d+s)}.
\label{eq:werner}
\end{eqnarray}
The hidden sign $s$ is fixed across preparations and has prior probability $1/2$ for each value. An experiment using $T$ data copies therefore receives $\hat{\rho}_s^{\otimes T}$, with each node holding its share of every copy. Neither processor receives the hidden sign or the source's preparation record.

Each data copy is accompanied by a fresh auxiliary block $\hat{\omega}_p$ of $r$ shared pairs, independent of the input and of all other blocks. This block is a probabilistic mixture of products of Bell states. For two qubits, the four Bell states are $(\ket{00}\pm\ket{11})/\sqrt{2}$ and $(\ket{01}\pm\ket{10})/\sqrt{2}$. The distribution $p$ specifies the joint probabilities of their labels across all $r$ pairs and is known through calibration; the label realised in an execution is hidden. At each node, every data qubit is measured together with its auxiliary qubit in this Bell basis. Let $Z_t$ be the complete pair of classical records from execution $t$, and write $Z^T=(Z_1,\ldots,Z_T)$. The quantum measurements act separately on each copy, while their records may be processed jointly.

A possibly randomised classical rule $\varphi_T$, which may depend on the known $p$, returns an inferred sign $\varphi_T(Z^T)\in\{+1,-1\}$. Its equal-prior error is
\begin{eqnarray}
P_{\mathrm{err}}(\varphi_T;p)
=\frac12\sum_{s\in\{+1,-1\}}
\Prob_{s,p}\!\left[\varphi_T(Z^T)\ne s\right],
\label{eq:task-risk}
\end{eqnarray}
where $\Prob_{s,p}$ includes the measurement outcomes for input $\hat{\rho}_s$, the supplied blocks, and any randomness used by the rule. For a target error $0<\delta<1/2$, define the data-copy cost by
\begin{eqnarray}
T_\Bell(p,\delta)
=\min\left\{T\in\mathbb N_{\ge1}:\ \exists\,\varphi_T,\quad
P_{\mathrm{err}}(\varphi_T;p)\le\delta\right\}.
\label{eq:task-cost}
\end{eqnarray}
The cost is infinite if no finite $T$ attains the target error. This optimisation permits arbitrary classical processing of the complete records, but fixes the local Bell measurement and the use of one unprocessed auxiliary block per copy. It does not optimise over other quantum measurements or entanglement-distillation procedures. A budget of $T$ data copies therefore consumes $T$ auxiliary blocks, or $rT$ auxiliary pairs; calibration consumes separate blocks.

Our objective is to bound $T_\Bell(p,\delta)$ from above and below as a function of $r$ and $p$, with the lower bound covering every classical decision rule. To isolate the role of correlations, we compare resource distributions with identical individual pair states while keeping the input hypotheses and quantum measurement fixed. Central measurements and unrestricted, unassisted local operations and classical communication provide separate benchmarks for evaluating this cost.

To describe the sector populations without the two-state promise, we allow any fixed joint density operator $\hat{\rho}$ and estimate $\theta(\hat{\rho})$ in Eq.~\eqref{eq:theta}. On each copy, both nodes first apply the same random unitary to their respective data registers, drawn independently between copies from the unitarily invariant, or Haar, distribution. This shared local randomisation preserves $\theta$ because $\hat{S}$ commutes with $\hat{U}\otimes\hat{U}$. An estimator $\widehat\theta_T$ may use the complete Bell records and the shared unitary choices. For prescribed $0<\eps\le1$ and $0<\delta<1/2$, its required guarantee is
\begin{eqnarray}
\sup_{\hat{\rho}\ge0,\ \tr\hat{\rho}=1}
\Prob_{\hat{\rho},p}\!\left[
\abs{\widehat\theta_T-\theta(\hat{\rho})}>\eps\right]
\le\delta,
\label{eq:task-estimation}
\end{eqnarray}
where the supremum includes all density operators on $\cH_A\otimes\cH_B$, including correlated inputs. The estimation cost is the smallest $T$ for which some estimator satisfies this uniform guarantee under the stated randomisation and readout. Both tasks therefore quantify the data-copy cost of reading the same global observable under a specified measurement and error criterion.

One use case is a symmetry diagnostic of an entanglement source that distributes banks of $r$ Bell pairs to two processors. A bank of $r$ pairs, each prepared in $(\ket{00}+\ket{11})/\sqrt{2}$, lies in the symmetric sector. For an actual, possibly correlated output, the antisymmetric-sector population is $p_{\mathrm{asym}}=\tr(\hat{\Pi}_-\hat{\rho})=(1-\theta)/2$. An estimate of $\theta$ within $\eps$ therefore determines this population within $\eps/2$. The test consumes dedicated input copies. The additional link pairs used for readout are counted separately from the pairs under test. This diagnostic detects antisymmetric population rather than complete agreement with the target: every state supported in the symmetric sector has the same ideal value $\theta=1$, including states orthogonal to the target Bell state.

\subsection{Bell labels and link noise} %------------------------------------------------------------------------------------------------------------------------

The data-copy cost defined above quantifies how efficiently a supplied resource supports the verification task. To compare resources at fixed individual pair quality, consider two suppliers whose auxiliary pairs have exactly the same individual states at every position in a block. One supplier introduces independent errors on different pairs; the other introduces a single unobserved error shared by all pairs. Would the two resources support equally efficient verification, or could their different correlations make one require exponentially more data copies than the other? Pair-by-pair characterization does not determine the joint distribution $p$, so it cannot by itself specify the noise relevant to the complete measurement records.

We therefore need a common description of the hidden resource errors and the exchange information carried by those records. Products of Bell states provide this description: their full labels specify the error pattern across all pairs, while each Bell vector has a definite exchange sign. Using these labels for both the auxiliary state and ideal measurement outcomes connects the resource statistics to the information being read. We represent the labels by binary strings. Write $\cG=\bbF_2^r\times\bbF_2^r$, where $\bbF_2=\{0,1\}$ has arithmetic modulo two. For $w=(a,b)\in\cG$ and $\ket{\Phi_0}=d^{-1/2}\sum_{j=0}^{d-1}\ket{j}\ket{j}$, set
\begin{eqnarray}
\hat{W}_w = \bigotimes_{j=1}^{r}\hat{X}^{a_j}\hat{Z}^{b_j}, \quad \ket{\Phi_w} = (\hat{\mathds{1}}\otimes\hat{W}_w)\ket{\Phi_0}, \quad \hat{\Phi}_w = \ketbra{\Phi_w}{\Phi_w},\quad \chi(w)=(-1)^{a\cdot b}.
\label{eq:bell}
\end{eqnarray}
Here $\hat{X}$ and $\hat{Z}$ are the single-qubit Pauli bit-flip and phase-flip operators. Labels add componentwise modulo two. The projectors are invariant under changes of Pauli phase. Transposition gives $\hat{W}_w^T=\chi(w)\hat{W}_w$, and hence
\begin{eqnarray}
\hat{S}\ket{\Phi_w}=\chi(w)\ket{\Phi_w}.
\label{eq:bell-swap}
\end{eqnarray}
For one pair, $\chi=-1$ only for the singlet label $(1,1)$. Consequently, a Bell label carries the exchange outcome through $\chi$; the issue is how much of this label information survives the noisy distributed measurement.

With this labeling, the auxiliary noise is specified by assigning probability $p_e$ to each full block label $e\in\cG$. The state of the $r$ auxiliary pairs on $A'B'$ is
\begin{eqnarray}
\hat{\omega}_p=\sum_{e\in\cG}p_e\hat{\Phi}_e,
\label{eq:resource}
\end{eqnarray}
where $p_e\ge0$ and $\sum_e p_e=1$. The entries of $p$ describe correlations among the pairs as well as their individual noise. The model assumes independent blocks and a calibrated distribution, not knowledge of the error label realised in any execution.

\subsection{Specified distributed measurement} %------------------------------------------------------------------------------------------------------------------------

\begin{figure*}[t]
\centering
\includegraphics[width=0.84\linewidth]{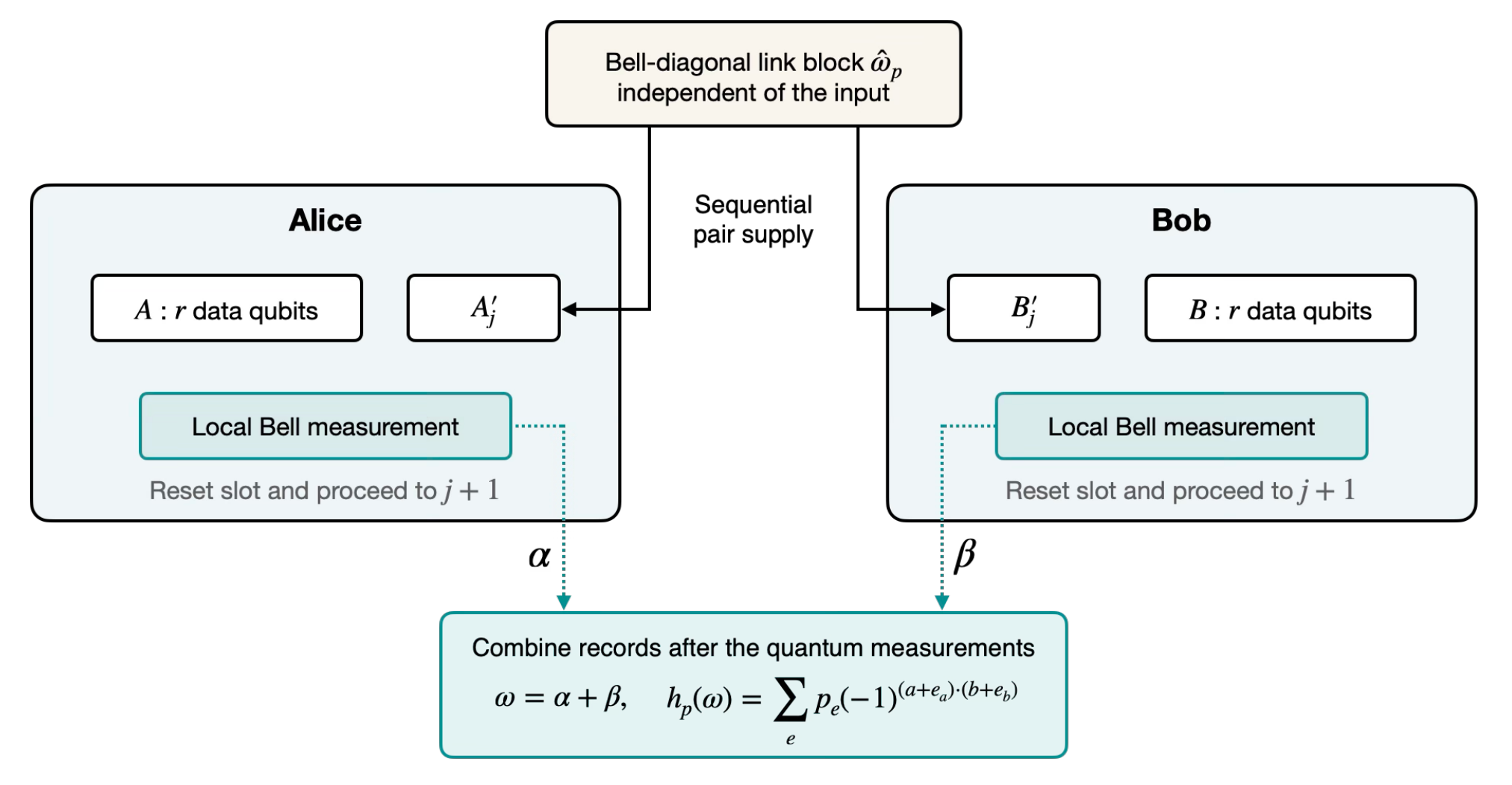}
\caption{Distributed Bell readout with sequential supply of the link pairs. Each node Bell-measures a data qubit with a local link qubit and reuses the link slot for the next pair. The dashed lines carry the two classical records to the decoder, which combines their labels as $\alpha+\beta$ and uses the calibrated resource distribution to infer the exchange information.}
\label{fig:protocol}
\end{figure*}

The two boxes labelled ``Local Bell measurement'' in Fig.~\ref{fig:protocol} represent the local readout operations defining the data-copy cost; both output records are retained. Alice measures $AA'$ in the tensor-product Bell basis and obtains $\alpha\in\cG$. Bob measures $BB'$ in the same basis and obtains $\beta$. Thus $Z_t=(\alpha_t,\beta_t)$ in execution $t$. No operation depends on the other node's data outcomes. A referee subsequently combines the records. The labels can be stored classically, so no quantum data must be retained after measurement.

For product and finite-memory link models, the pairs can be supplied and consumed sequentially. At a node, a Bell measurement uses one data qubit and one communication-qubit slot, which is reset before the next pair arrives. The peak working memory is therefore $r+1$ qubits. This statement assumes a sequential source interface. Unreleased source memory, entanglement-generation attempts, heralding, and source control traffic are separate resources. A physical link still exchanges classical heralding and control messages.

Local operations are ideal in the basic model, so the supplied resource is the source of noise in this measurement.

%==============================================================================================================================
\section{Central and Unassisted Benchmarks}\label{sec:benchmarks}
%==============================================================================================================================

The distributed measurement uses an auxiliary block to recover information that a central instrument can access directly. To determine whether this assistance is useful, we need a reference: how costly is the same task when no auxiliary entanglement is supplied? We allow the unassisted processors arbitrary local operations and classical communication (LOCC). Each processor may store all $T$ input registers, act jointly on them, and adapt its operations to classical messages from the other processor, with no limit on communication rounds. Quantum transmission between the nodes is not allowed. Classical messages can coordinate these local operations, but they do not provide unrestricted joint quantum operations across the nodes.

Here, ``unassisted'' does not mean that the input must be unentangled. The processors may exploit all correlations already present in the unknown input; only separately supplied auxiliary entanglement is excluded. These permissions are more generous than those of the fixed local readout in Sec.~\ref{sec:model}, so the lower bound also applies to any unassisted implementation within that architecture. A central processor, by contrast, can measure the exchange sector directly. The following exact optimum, obtained by Matthews and Winter~\cite{MatthewsWinter2009}, quantifies the resulting cost of separation.

\begin{proposition}[Central and unassisted discrimination]\label{prop:baseline}
A central processor distinguishes $\hat{\rho}_+$ and $\hat{\rho}_-$ perfectly from one copy. Without auxiliary entanglement, the optimal equal-prior error from $T$ copies under arbitrary LOCC is
\begin{eqnarray}
P_{\mathrm{err}}^{\LOCC}(T)
=\frac12\left(\frac{d-1}{d+1}\right)^T.
\label{eq:locc-error}
\end{eqnarray}
The same lower bound holds for measurements with positive partial transpose across $A^T:B^T$.
\end{proposition}

\begin{proof}---The states have orthogonal supports $\hat{\Pi}_+$ and $\hat{\Pi}_-$, so the central measurement $\{\hat{\Pi}_+,\hat{\Pi}_-\}$ identifies the hypothesis perfectly. For the distributed optimum, we prove a lower bound and then give a protocol attaining it.

Let $\Gamma$ denote transposition of Bob's matrix indices, leaving Alice's unchanged. This is a mathematical tool for the bound, not a physical operation. Every LOCC measurement effect is a sum of positive product operators, or a limit of such sums, and therefore remains positive under $\Gamma$. It suffices to bound the larger class of measurements whose effects have this positive-partial-transpose property. Put $t=(d-1)/(d+1)$ and define
\begin{eqnarray}
\hat{X}_T=\hat{\rho}_+^{\otimes T}-t^T\hat{\rho}_-^{\otimes T}.
\label{eq:xt}
\end{eqnarray}
The weight $t^T$ makes this difference positive after partial transposition. To verify this, Eq.~\eqref{eq:swap} gives
\begin{eqnarray}
\hat{S}^\Gamma=d\hat{\Phi}_0,
\quad
\hat{\rho}_s^\Gamma=\frac{\hat{\mathds{1}}+sd\hat{\Phi}_0}{d(d+s)}.
\label{eq:werner-pt}
\end{eqnarray}
The operators $\hat{\rho}_+^\Gamma$ and $\hat{\rho}_-^\Gamma$ commute. Their eigenvalues on the range of $\hat{\Phi}_0$ are $1/d$ and $-1/d$, respectively; on its orthogonal complement they are $1/[d(d+1)]$ and $1/[d(d-1)]$. A tensor sector with $j$ factors in the former subspace and $T-j$ in the latter therefore has eigenvalue
\begin{eqnarray}
\lambda_j
&=&\left(\frac1d\right)^j\left[\frac1{d(d+1)}\right]^{T-j}
-t^T\left(-\frac1d\right)^j\left[\frac1{d(d-1)}\right]^{T-j}\nonumber\\
&=&\frac{1-(-t)^j}{d^T(d+1)^{T-j}}\ge0.
\label{eq:xt-eigen}
\end{eqnarray}
Since $0<t<1$, this proves $\hat{X}_T^\Gamma\ge0$ for every $T$.

Let $\hat{M}$ be the effect declaring minus, with $0\le\hat{M}\le\hat{\mathds{1}}$ and $\hat{M}^\Gamma\ge0$. Define $A=\tr(\hat{M}\hat{\rho}_+^{\otimes T})$ and $B=\tr(\hat{M}\hat{\rho}_-^{\otimes T})$. Thus $A$ is the error probability under plus, while $B$ is the success probability under minus. Positivity gives
\begin{eqnarray}
A-t^TB=\tr(\hat{M}^\Gamma\hat{X}_T^\Gamma)\ge0.
\end{eqnarray}
The inequality links the two hypotheses: any outcome that identifies minus with probability $B$ must also occur under plus with probability at least $t^TB$. Thus, improving the detection of minus necessarily leaves a nonzero probability of incorrectly declaring minus under plus.
The two conditional errors are $A$ and $1-B$. Their equal-prior average, using $B\le1$, obeys
\begin{eqnarray}
P_{\mathrm{err}}=\frac{A+1-B}{2}
\ge\frac{1-(1-t^T)B}{2}\ge\frac{t^T}{2}.
\end{eqnarray}
This bounds every LOCC protocol, including collective local processing of all copies.

For achievability, both parties measure each copy in the computational basis and compare their outcomes $i,j$. Eq.~\eqref{eq:werner} gives the matching probability
\begin{eqnarray*}
\Prob_s(i=j)=\sum_{i=0}^{d-1}\bra{ii}\hat{\rho}_s\ket{ii}
=\frac{1+s}{d+s}.
\end{eqnarray*}
It is zero under minus and $2/(d+1)$ under plus. Declare plus if any pair of outcomes matches, and minus otherwise. The minus hypothesis has zero error; under plus, an error requires no match in any of the $T$ independent copies, with probability $[1-2/(d+1)]^T=t^T$. The average error is therefore $t^T/2$, attaining the lower bound.
\end{proof}

The cost has a concrete statistical origin. A matching pair of local outcomes certifies the plus hypothesis, but this event becomes rare as $d$ grows. Reliable inference requires enough repetitions to detect it. Because $-\log t=\log[(d+1)/(d-1)]=\Theta(d^{-1})$, Eq.~\eqref{eq:locc-error} requires $\Theta_\delta(d)=\Theta_\delta(2^r)$ copies for fixed error $\delta\in(0,1/2)$. Crucially, the converse shows that more elaborate local processing cannot improve this scaling. It also holds for worst-case conditional error: such an error bound implies the same average-error bound, while average error at most $\delta/2$ is sufficient to make both conditional errors at most $\delta$.

This optimum gives auxiliary assistance a precise standard to meet. At fixed error, an assisted protocol whose data-copy cost grows more slowly than $d$ improves on every unassisted LOCC strategy, even those with larger local memories and unrestricted classical communication. Merely producing informative records is not enough to establish such an advantage. Conversely, the processors can always ignore an unhelpful resource and use the achieving protocol above. This comparison concerns consumed data copies; the effort required to supply auxiliary blocks remains a separate resource cost.

A perfect block $\hat{\Phi}_0$ reaches the opposite endpoint: the local Bell measurements recover the central Bell labels and give one-copy, zero-error discrimination. A noisy block has a hidden resource label, so it need not preserve that perfect readout. The central question is therefore how much of the gap between one copy and order $d$ copies can be closed, and which property of the supplied block determines the distinguishability retained in the complete records. A useful criterion must convert the statistics of a whole noisy block into a sharp repetition budget, without treating every error pattern as a separate case.

%==============================================================================================================================
\section{Noisy Bell Records and Their Sample Cost}\label{sec:main}
%==============================================================================================================================

The central and unassisted benchmarks leave a gap between one data copy and order $d$ copies. A noisy auxiliary block is useful only insofar as it helps close that gap. The question is therefore not simply whether the local measurements produce correlated outcomes, but how much evidence those outcomes retain about the exchange sector. We answer it for the specified Bell readout, allowing arbitrary classical processing of its complete records. Fixing the local quantum measurements leaves every decoder available, so an achievable protocol alone cannot settle the question. The goal is to identify a property of the supplied block that determines both how efficiently its records can be used and the cost that no decoder can avoid.

\subsection{The induced classical channel} %------------------------------------------------------------------------------------------------------------------------

The two local outcomes can each appear random while their relation still carries the desired information. For an ideal resource, adding their labels recovers the label of a central Bell measurement. A resource error adds an unknown shift to that label. Thus the quantum readout induces a classical channel: an ideal input label is altered according to the calibrated distribution of resource errors. Identifying this channel also determines which part of the full physical record must be retained.

\begin{lemma}[Complete transcript and sufficient record]\label{lem:transcript}
For the input $\hat{\rho}_s$ and the resource in Eq.~\eqref{eq:resource}, let $w=\alpha+\beta$. Then,
\begin{eqnarray}
\Prob_s(\alpha,\beta) = d^{-2}P_s(\alpha+\beta),
\quad
P_s(w) = \frac{1+sh_p(w)}{d(d+s)},
\quad
h_p(w) = \sum_e p_e\chi(w+e).
\label{eq:record}
\end{eqnarray}
The variable $\alpha$ is uniform and independent of $w$. Consequently, the complete physical record has no additional hypothesis information beyond $w$.
\end{lemma}

\begin{proof}---By Eq.~\eqref{eq:bell-swap}, the input is a Bell mixture with probabilities
\begin{eqnarray}
q_s(x)=\frac{1+s\chi(x)}{d(d+s)}.
\label{eq:signal-label}
\end{eqnarray}
For a fixed signal $\ket{\Phi_x}_{AB}$ and resource $\ket{\Phi_e}_{A'B'}$, contraction with the two local Bell bras gives zero unless $\alpha+\beta=x+e$. When this equality holds, its modulus is $1/d$. To see the selection rule directly, write all four Bell vectors with their factors $d^{-1/2}$ and contract the repeated indices. The remaining factor is $d^{-2}$ times the trace of a product of four Pauli operators. By Pauli trace orthogonality, the trace has modulus $d$ when the labels sum to zero and vanishes otherwise. Transposition can introduce a sign, but cannot change this modulus. Hence
\begin{eqnarray}
\Prob(\alpha,\beta\mid x,e)
=d^{-2}{\mathds{1}}\{\alpha+\beta=x+e\}.
\label{eq:swapping}
\end{eqnarray}
For fixed $x,e$, there are $d^2$ allowed pairs of outcomes: each $\alpha$ determines exactly one $\beta$. The probabilities in Eq.~\eqref{eq:swapping} therefore sum to one. Averaging over the input and resource labels gives
\begin{eqnarray*}
P_s(w)=\sum_e p_eq_s(w+e)
=\frac{1+s\sum_e p_e\chi(w+e)}{d(d+s)},
\end{eqnarray*}
which proves Eq.~\eqref{eq:record}. The map $(\alpha,\beta)\leftrightarrow(\alpha,w)$ is one-to-one, and its joint probability factorises as $d^{-2}P_s(w)$. Hence $\alpha$ is uniform, independent of $w$, and independent of the hypothesis. Retaining it cannot improve a decision already based on $w$.
\end{proof}

The index contraction and its normalization are expanded in Appendix~\ref{app:bell-calculations}. The reduction to $w$ is therefore an information-preserving compression of the full record. Its score $h_p(w)$ averages the ideal exchange sign over possible resource errors using the known weights $p_e$; it does not require identifying the error realised in an execution. These weights are the calibrated prior distribution, not the error probabilities conditioned on the observed record. The resulting score specifies both hypothesis distributions through Eq.~\eqref{eq:record}.

\begin{corollary}[Ideal central statistics]\label{cor:ideal}
If $p_0=1$, the distributed record is exactly a central Bell-measurement label, up to the independent uniform variable $\alpha$. Its exchange sign is $\chi(w)$. The distributed protocol therefore reproduces the central exchange measurement on any input state and distinguishes Eq.~\eqref{eq:werner} without error in one execution.
\end{corollary}

\begin{proof}---For a pure perfect resource, contraction in the preceding proof induces the Bell effect $d^{-2}\hat{\Phi}_w$ for each physical record $(\alpha,\beta)$. This identity is an operator statement and therefore holds for arbitrary, possibly nondiagonal input states. Summing over the $d^2$ values of $\alpha$ gives $\hat{\Phi}_w$, the central Bell effect. Grouping these effects by their signs in Eq.~\eqref{eq:bell-swap} gives the exchange outcome.
\end{proof}

The ideal case fixes the reference point of the channel: local Bell measurements recover exactly the central exchange statistics. With noise, the same hardware still produces the complete record, but the hidden shifts can make the two hypothesis distributions overlap. The statistical cost is set by how much of their separation survives this averaging.

\subsection{An orthogonality identity} %------------------------------------------------------------------------------------------------------------------------

The channel formula makes the next issue precise: which feature of the resource determines the surviving separation? To compare all possible labels on the same footing, let $U$ be the uniform distribution on $\cG$, with $U(w)=d^{-2}$, and put $m=d^{-1}$. Scalar expectations with respect to $U$ are denoted by $\Exp_U$. The actual record probabilities, relative to this reference, satisfy
\begin{eqnarray*}
\frac{P_s(w)}{U(w)}
=\frac{1+sh_p(w)}{1+sm}
=1+\frac{s}{1+sm}\bigl[h_p(w)-m\bigr].
\end{eqnarray*}
Thus the useful signal resides in the departure of $h_p(w)$ from $m$. If the score equals $m$ everywhere, both distributions reduce to $U$ and all discrimination information disappears. The resource question has therefore become concrete: what property of the supplied quantum state fixes this variation across records? Define the block's purity above the fully mixed value by
\begin{eqnarray}
V_p=\tr(\hat{\omega}_p^2)-d^{-2}.
\label{eq:v}
\end{eqnarray}
Within this family $\tr(\hat{\omega}_p^2)=\sum_e p_e^2$ is the probability that two independent blocks carry the same complete error label. Subtracting $d^{-2}$ removes the coincidence probability of a uniform distribution. This is a property of the supplied state; the score variation is a property of the induced measurement channel. Orthogonality of the translated exchange signs supplies the exact connection between them. Here $U$ is the uniform reference distribution used in the calculation; actual records follow $P_s$.

\begin{lemma}[Translated exchange signs]\label{lem:orthogonality}
The functions $w\mapsto\chi(w+e)$ satisfy
\begin{eqnarray}
\Exp_U[\chi(w+e)] = m,
\quad
\Exp_U[\chi(w+e)\chi(w+f)] = {\mathds{1}}\{e=f\}.
\label{eq:orthogonality}
\end{eqnarray}
Consequently,
\begin{eqnarray}
\Exp_U[h_p]=m,
\quad
\Exp_U[h_p^2]=\sum_e p_e^2,
\quad
\Var_U(h_p)=V_p.
\label{eq:purity-identity}
\end{eqnarray}
\end{lemma}

\begin{proof}---For $b\ne0$, choose a position where $b$ is one. Pairing each string $a$ with the string obtained by flipping that position cancels the terms $(-1)^{a\cdot b}$. For $b=0$, all $d$ terms are one. Summing first over $a$ therefore gives $\sum_w\chi(w)=d$. Translation only permutes the labels and preserves this sum. Write $e=(u,v)$ and $f=(u',v')$. The exponent in $\chi(w+e)\chi(w+f)$ is
\begin{eqnarray}
a\cdot(v+v')+b\cdot(u+u')+u\cdot v+u'\cdot v'.
\end{eqnarray}
The same cancellation over $a$ and $b$ makes the product's uniform average vanish unless $v=v'$ and $u=u'$. When both equalities hold, the product is one. Consequently, averaging the score gives $\Exp_U[h_p]=m\sum_ep_e=m$, while
\begin{eqnarray*}
\Exp_U[h_p^2]
=\sum_{e,f}p_ep_f\Exp_U[\chi(w+e)\chi(w+f)]
=\sum_ep_e^2.
\end{eqnarray*}
Since $\hat{\omega}_p$ is diagonal in an orthonormal basis, its purity is also $\sum_e p_e^2$. Subtracting the squared mean $m^2=d^{-2}$ proves the variance identity.
\end{proof}

The identity makes the decisive identification: \emph{the score variance under the uniform reference is exactly the excess purity of the entire supplied block}. Distinct error labels contribute orthogonal sign patterns, so their cross terms cancel in the squared score. The surviving label-coincidence probability, after subtraction of the uniform baseline, is precisely the quantum state's excess purity. Arbitrarily correlated errors obey the same identity. A property of the whole auxiliary state has thus acquired a direct meaning as the strength of the classical discrimination signal. In particular, $0\le V_p\le1-d^{-2}$. Equality $V_p=0$ holds exactly for the maximally mixed resource. In that case Eq.~\eqref{eq:record} is uniform under both hypotheses and the Bell record is uninformative. The parties can still ignore the resource and attain the unassisted cost in Proposition~\ref{prop:baseline}. This distinction keeps the information in the specified readout separate from what other LOCC measurements can recover.

\subsection{Matching sample bounds} %------------------------------------------------------------------------------------------------------------------------

A nonzero score variance establishes that the records are informative, but does not yet tell us whether they are useful at a manageable repetition cost. An achievable error bound alone would also leave open whether another decoder could do much better. We therefore need matching upper and lower bounds on the number of records. The useful intermediate quantity is the affinity, which measures the overlap of the two distributions: it is one for identical distributions and zero for disjoint supports. Unlike the optimal error itself, affinity multiplies under independent repetitions. Define
\begin{eqnarray}
\mathcal B_p=\sum_w\sqrt{P_+(w)P_-(w)} = \frac{\Exp_U\bigl[\sqrt{1-h_p^2}\bigr]}{\sqrt{1-m^2}}.
\label{eq:affinity}
\end{eqnarray}

\begin{lemma}[Affinity and resource purity]\label{lem:affinity}
For all $r\ge1$ and all resource distributions,
\begin{eqnarray}
V_p\le2(1-\mathcal B_p)\le\frac{16}{3}V_p.
\label{eq:affinity-bounds}
\end{eqnarray}
\end{lemma}

\begin{proof}---Write the densities relative to $U$ as $R_+=P_+/U=(1+h_p)/(1+m)$ and $R_-=P_-/U=(1-h_p)/(1-m)$. For a score value $h=h_p(w)\in[-1,1]$, their difference is $2(h-m)/(1-m^2)$. Multiplying the difference of their square roots by their sum gives
\begin{eqnarray}
(\sqrt{R_+}-\sqrt{R_-})^2
=\frac{4(h-m)^2}{(1-m^2)^2(\sqrt{R_+}+\sqrt{R_-})^2}.
\label{eq:rationalisation}
\end{eqnarray}
The denominator factor can be bounded uniformly in the record. Cauchy--Schwarz gives $(\sqrt{R_+}+\sqrt{R_-})^2\le4/(1-m^2)$. For the opposite bound, discard the nonnegative cross term and use $h\le1$:
\begin{eqnarray*}
(\sqrt{R_+}+\sqrt{R_-})^2
\ge R_++R_-=
\frac{2(1-mh)}{1-m^2}\ge\frac{2}{1+m}.
\end{eqnarray*}
Substituting these bounds into Eq.~\eqref{eq:rationalisation} and averaging, with $\Exp_U[(h_p-m)^2]=V_p$, yields
\begin{eqnarray}
\frac{V_p}{1-m^2} \le \Exp_U\bigl[(\sqrt{R_+}-\sqrt{R_-})^2\bigr]
\le\frac{2(1+m)V_p}{(1-m^2)^2}.
\end{eqnarray}
Normalisation gives $\Exp_U[R_+]=\Exp_U[R_-]=1$, so the middle expression is $2(1-\mathcal B_p)$. Since $0<m\le1/2$, its coefficients are bounded independently of the register size, proving Eq.~\eqref{eq:affinity-bounds}.
\end{proof}

Appendix~\ref{app:statistical-calculations} gives the explicit pointwise bounds and the testing identities used below. The affinity bounds close the remaining logical gap. They tie the one-record overlap to excess block purity with constants independent of both the register size and the error distribution. Because affinity multiplies across independent executions, the same block quantity controls an achievable copy budget and an unavoidable one. The resulting theorem turns the variance identity into the operational answer to the resource question.

\begin{theorem}[Sample cost of complete Bell records]\label{thm:discrimination}
Fix $\delta\in(0,1/2)$. For the complete-record discrimination cost $T_\Bell(p,\delta)$ defined in Eq.~\eqref{eq:task-cost} and $V_p>0$,
\begin{eqnarray}
T_\Bell(p,\delta)=\Theta_\delta(V_p^{-1}),
\label{eq:sample-law}
\end{eqnarray}
with constants independent of $r$ and $p$. More explicitly, the optimal error satisfies
\begin{eqnarray}
\frac{1-\sqrt{1-\mathcal B_p^{\,2T}}}{2} \le P_{\rm err,opt}(T) \le \frac{\mathcal B_p^{\,T}}2 \le \frac12\exp(-TV_p/2).
\label{eq:finite-error}
\end{eqnarray}
If $V_p=0$, no number of these records gives error below $1/2$.
\end{theorem}

\begin{proof}---For two classical distributions $P,Q$, choosing the more likely hypothesis for each record gives optimal equal-prior error $\frac12\sum_w\min\{P(w),Q(w)\}=(1-\TV(P,Q))/2$, where $\TV(P,Q)=\frac12\sum_w|P(w)-Q(w)|$ is the total variation distance. The elementary inequalities
\begin{eqnarray}
\frac12\sum_w\min\{P(w),Q(w)\} \le \frac12\sum_w\sqrt{P(w)Q(w)} \quad\text{and}\quad \TV(P,Q) \le \sqrt{1-\left(\sum_w\sqrt{P(w)Q(w)}\right)^2}
\label{eq:tv-affinity}
\end{eqnarray}
bound this optimal error in both directions. For the second inequality, write $P-Q=(\sqrt P-\sqrt Q)(\sqrt P+\sqrt Q)$ and apply Cauchy--Schwarz. The squared norms of these two factors are $2-2\mathcal B$ and $2+2\mathcal B$, respectively, where $\mathcal B=\sum_w\sqrt{P(w)Q(w)}$. This yields the classical Fuchs--van de Graaf bound~\cite{Fuchs1999}. For $T$ independent records, the probability products separate inside the sum, giving
\begin{eqnarray*}
\sum_{w_1,\ldots,w_T}\prod_{t=1}^T\sqrt{P_+(w_t)P_-(w_t)}
=\mathcal B_p^T.
\end{eqnarray*}
Applying Eq.~\eqref{eq:tv-affinity} to these product distributions gives the first two bounds in Eq.~\eqref{eq:finite-error}. Lemma~\ref{lem:affinity} gives $\mathcal B_p\le1-V_p/2\le e^{-V_p/2}$ and hence the final bound. Thus,
\begin{eqnarray}
T\ge\left\lceil\frac2{V_p}\log\frac1{2\delta}\right\rceil
\label{eq:upper-t}
\end{eqnarray}
is sufficient.

For the lower bound, put $a_\delta=4\delta(1-\delta)<1$. Eq.~\eqref{eq:finite-error} implies $\mathcal B_p^{2T}\le a_\delta$ whenever the error is at most $\delta$. If $0<V_p\le3/16$, then $\mathcal B_p\ge1-8V_p/3\ge1/2$. The inequality $-\log(1-z)\le2z$ for $0\le z\le1/2$ gives $-\log\mathcal B_p\le16V_p/3$. Taking logarithms of the necessary condition $\mathcal B_p^{2T}\le a_\delta$ now gives
\begin{eqnarray}
T\ge\frac{3}{32V_p}\log\frac1{a_\delta}.
\label{eq:lower-t}
\end{eqnarray}
If $V_p>3/16$, the necessary condition $T\ge1$ gives $T\ge3/(16V_p)$. These cases establish Eq.~\eqref{eq:sample-law}. Lemma~\ref{lem:transcript} transfers the result from $w$ to the full physical record. The zero-variance case was identified above.
\end{proof}

This is the first main result: \emph{the optimal fixed-error cost of these Bell records is governed by the inverse excess purity of the supplied block}. The upper bound establishes sufficiency; the matching lower bound establishes necessity for every classical processing of the complete records. The calibrated distribution determines how records should be weighted, while this single scalar determines how many are needed, up to constants at fixed error. A concrete decoder attains the stated upper bound by accumulating the evidence from each execution. Its single-record log-likelihood ratio is
\begin{eqnarray}
\ell_p(w)=\log\frac{P_+(w)}{P_-(w)}=
\log\frac{1+h_p(w)}{1-h_p(w)}
-\log\frac{1+m}{1-m}.
\label{eq:llr}
\end{eqnarray}
Declare plus if $\sum_{t=1}^T\ell_p(w_t)\ge0$, and minus otherwise. A record with $h_p=1$ or $-1$ fixes the corresponding hypothesis whenever the other hypothesis assigns it zero probability. Such support cases are handled before evaluating logarithms.

The law turns the original resource question into a quantitative design criterion. If excess purity becomes small, every classical processing of these records faces the corresponding increase in data copies. If it remains bounded away from zero, the copy budget stays bounded even as the registers grow. Correlations can therefore alter verification cost by changing the purity of the entire block while leaving every individual pair state unchanged. The same identity that determines the statistical cost explains why separate link descriptions can miss the resource that controls it.

The scope is equally important: the measurement is fixed, and the optimality concerns every classical processing of its complete records. The purity quantity need not be monotone under general LOCC transformations of the resource. Moreover, the exact finite-copy error depends on the full distribution of $h_p$; the law fixes its scaling at a fixed target error, not a universal error curve. A perfect resource already has zero error in one execution. These distinctions allow the purity law to serve as a precise comparison of supplied blocks without confusing direct readout with unrestricted resource preprocessing.

%==============================================================================================================================
\section{Independent Errors and Correlated Link Blocks}\label{sec:noise}
%==============================================================================================================================

The excess-purity law identifies the quantity governing direct readout. We now ask how far the cost can change while every individual link remains exactly the same. Independent errors first show how uncertainty accumulates across a block. A common error then removes this accumulation without improving any individual pair, producing an exponential difference in the required data copies. At the uniform-error endpoint, the separation survives even arbitrary collective LOCC. The resulting separation shows that identical individual link states can support fundamentally different optimal verification costs. In the direct-readout comparisons, the data hypotheses and local Bell measurements remain fixed, so any change in their sample cost comes from the supplied block and the information retained from its measurement. For one-pair expressions, $\hat{\Phi}_e$ and $\chi(e)$ denote the $r=1$ versions of Eq.~\eqref{eq:bell}. A string of such pair labels specifies the full block label.

\subsection{Independent depolarised Bell pairs} %------------------------------------------------------------------------------------------------------------------------

For independent depolarisation, each additional pair contributes its own uncertainty to the block. Since the purity factorises, the general law makes this accumulation quantitative and gives a direct test of whether improved individual links can offset the unassisted repetition cost. Consider
\begin{eqnarray}
\hat{\omega}_p=\bigotimes_{i=1}^r\hat{\tau}_{v_i},
\quad
\hat{\tau}_{v_i}=v_i\hat{\Phi}_0+(1-v_i)\hat{\mathds{1}}/4,
\label{eq:isotropic}
\end{eqnarray}
where $0 \le v_i \le 1$. The visibility $v_i$ weights the perfect Bell component; it is distinct from the probability of the ideal label, because the fully mixed component also contributes to that label.

\begin{corollary}[Independent-link exponent]\label{cor:independent}
For Eq.~\eqref{eq:isotropic},
\begin{eqnarray}
h_p(w) = \prod_{i=1}^r\left[v_i\chi(w_i)+\frac{1-v_i}{2}\right],
\quad
V_p = 4^{-r}\left[\prod_{i=1}^r(1+3v_i^2)-1\right].
\label{eq:independent}
\end{eqnarray}
The score and likelihood take $O(r)$ arithmetic operations per record. For a fixed common $v>0$,
\begin{eqnarray}
T_\Bell=\Theta_\delta\left(\left[\frac4{1+3v^2}\right]^r\right).
\label{eq:independent-exponent}
\end{eqnarray}
This exponent is smaller than the unassisted exponent $2^r$ precisely when $v>1/\sqrt3$.
\end{corollary}

\begin{proof}---The Bell probabilities of $\hat{\tau}_{v_i}$ are $F_i=(1+3v_i)/4$ for label zero and $(1-v_i)/4$ for each other label. The four one-pair exchange signs sum to two, including after a translation. The translated sign therefore has average $v_i\chi(w_i)+(1-v_i)/2$. Independence makes the block average a product of these one-pair averages, proving the score formula.

The purity of one pair is
\begin{eqnarray*}
F_i^2+3\left(\frac{1-v_i}{4}\right)^2
=\frac{1+3v_i^2}{4}.
\end{eqnarray*}
Purity multiplies under tensor products, and subtracting $4^{-r}$ gives the second formula. For fixed $v>0$, the subtracted term is asymptotically negligible. Theorem~\ref{thm:discrimination} then proves Eq.~\eqref{eq:independent-exponent}. Comparing the exponential bases, $4/(1+3v^2)<2$ is equivalent to $v>1/\sqrt3$.
\end{proof}

In terms of pair fidelity $F=(1+3v)/4$, the boundary is $F=(1+\sqrt3)/4$. This is a comparison of asymptotic growth rates: above the boundary, direct readout has a smaller exponential base than the optimal unassisted protocol. It does not assert an advantage at every finite block size. It also concerns the supplied pairs used directly; distillation or other preprocessing changes the resource state and can change its sample cost.

The usefulness of these pairs also depends on which information survives classical processing. With perfect links, the exchange sign alone suffices. With noisy links, two Bell labels with the same exchange sign can carry different evidence about the input. Compressing the record to that sign can therefore discard information already acquired by the measurement. To quantify this loss, retain only $Y=\chi(w)$. Lemma~\ref{lem:orthogonality} gives $\Exp_U[\chi]=d^{-1}$ and $\Exp_U[\chi h_p]=p_0$, where $p_0$ is the probability that the full resource label is zero. Substitution in the record distribution yields
\begin{eqnarray}
\mu_s=\Exp_s[Y]=\frac{1+s d\,p_0}{d+s}.
\label{eq:parity-mean}
\end{eqnarray}
For independent identical pairs $p_0=F^r$, and
\begin{eqnarray}
\mu_+-\mu_-=\frac{2(d^2F^r-1)}{d^2-1}.
\label{eq:parity-gap}
\end{eqnarray}
Thus the parity record responds only to one particular block probability, whereas the complete record exploits the score variation associated with the full block purity.

To translate this difference into a sample cost, write $b_s=\Prob_s(Y=+1)=(1+\mu_s)/2$. For fixed $0<v<1$, both probabilities approach $1/2$ and their difference is $\Theta(F^r)$. Their affinity $\mathcal B_Y=\sqrt{b_+b_-}+\sqrt{(1-b_+)(1-b_-)}$ satisfies
\begin{eqnarray*}
2(1-\mathcal B_Y)
=(\sqrt{b_+}-\sqrt{b_-})^2
+(\sqrt{1-b_+}-\sqrt{1-b_-})^2.
\end{eqnarray*}
Rationalising each difference gives a numerator $(b_+-b_-)^2$ and a denominator bounded above and below near $1/2$. Hence the affinity deficit is $\Theta(F^{2r})$, and the argument of Theorem~\ref{thm:discrimination} gives parity-only cost $\Theta_\delta(F^{-2r})$.

For example, $F=0.7$ gives the asymptotic bases $1/F^2\simeq2.041$ and $[F^2+(1-F)^2/3]^{-1}\simeq1.923$ for parity and complete records, respectively, compared with the unassisted base two. At this fidelity the full record improves on the optimal unassisted sample exponent, while the parity record has a larger exponent than the unassisted strategy. The quantum measurements and auxiliary blocks are identical in the two assisted procedures. Their different performance comes entirely from the decision to preserve or discard the measured labels.

Complete records improve the exponent, but cannot remove the accumulation of independent uncertainty: a fixed nonzero independent infidelity still leaves an exponential sample cost. To obtain polynomial or bounded cost by this route, the individual pairs must improve as the block grows. If $v=v_r$ approaches one, Eq.~\eqref{eq:independent} shows that the cost is polynomial in $r$ if and only if $r(1-v_r)=O(\log r)$. It is bounded if and only if $r(1-v_r)=O(1)$. Indeed, $-\log[(1+3v_r^2)/4]=\Theta(1-v_r)$ near one, so the cost grows as $\exp[\Theta(r(1-v_r))]$. These statements assume that the unmodified resource is used directly.

\subsection{Identical pair states with different block correlations} %------------------------------------------------------------------------------------------------------------------------

The independent-error limitation raises the central question: can the scaling change without improving a single pair? The purity law suggests that it can, because one-pair density operators do not determine the purity of the joint block. To isolate this distinction, we compare two suppliers with the same Bell probabilities at every position. One draws an error separately for each pair; the other draws one error and applies it to every pair in that execution. Let
\begin{eqnarray}
\hat{\tau}=\sum_{e\in\bbF_2^2}p_e\hat{\Phi}_e,
\quad
\gamma=\sum_ep_e^2.
\end{eqnarray}
Compare the two blocks
\begin{eqnarray}
\hat{\omega}_{\mathrm{ind}} = \hat{\tau}^{\otimes r}, \quad \hat{\omega}_{\mathrm{com}} = \sum_ep_e\hat{\Phi}_e^{\otimes r}.
\label{eq:common}
\end{eqnarray}

\begin{corollary}[Same pair marginals, different sample costs]\label{cor:common}
Every pair marginal of the blocks in Eq.~\eqref{eq:common} equals $\hat{\tau}$. Their excess purities are
\begin{eqnarray}
V_{\mathrm{ind}}=\gamma^r-4^{-r},
\quad
V_{\mathrm{com}}=\gamma-4^{-r}.
\label{eq:common-v}
\end{eqnarray}
For fixed $1/4<\gamma<1$,
\begin{eqnarray}
T_{\mathrm{ind}}=\Theta_\delta(\gamma^{-r}),
\quad
T_{\mathrm{com}}=\Theta_\delta(1).
\label{eq:common-cost}
\end{eqnarray}
Both scores are evaluable in $O(r)$ arithmetic operations.
\end{corollary}

\begin{proof}---Tracing out all but one pair leaves $\sum_ep_e\hat{\Phi}_e=\hat{\tau}$ for either source. For independent draws, the sum of squared block probabilities factorises, giving purity $\gamma^r$. For a common draw, the four vectors underlying the mixture are mutually orthogonal and retain their weights $p_e$, so the purity is $\gamma$, independently of $r$. Subtracting $4^{-r}$ proves Eq.~\eqref{eq:common-v}. For fixed $1/4<\gamma<1$, this subtraction is negligible in the independent case and the common-error excess purity stays bounded away from zero. Theorem~\ref{thm:discrimination} gives the stated costs.

The independent score is a product of one-pair averages. For a common error the score is
\begin{eqnarray}
h_{\mathrm{com}}(w)=\sum_ep_e\prod_{i=1}^r\chi(w_i+e).
\label{eq:common-score}
\end{eqnarray}
Each product can be accumulated along the record, and there are at most four possible common labels. Both scores therefore require only a constant number of operations per pair.
\end{proof}

The difference is already exponential for direct readout. Independent errors spread the weight over exponentially many strings, whereas the common-error source has at most four possible strings, regardless of block length. The hidden error has not disappeared; its uncertainty no longer grows by an independent contribution at every pair. Every separate pair inspection nevertheless gives the same state. Thus, a complete specification of individual links can still miss the distinction that controls the direct measurement's repetition budget.

The exponential gap for direct readout leaves a sharper question: could a better local measurement remove it? The uniform case $\gamma=1/4$ shows that the separation survives optimization over all local measurements. Here the independent block has exactly zero excess purity, so the direct-readout asymptotic formula for $\gamma>1/4$ cannot be extrapolated to this endpoint. Write $T_\LOCC(\hat{\omega},\delta)$ for the minimum data-copy cost of distinguishing the Werner states in Eq.~\eqref{eq:werner} at equal-prior error at most $\delta$. The two nodes may perform arbitrary collective LOCC. Their only auxiliary shared resource is one independent block $\hat{\omega}$ per data copy.

\begin{samepage}
\begin{corollary}[Exponential separation under unrestricted LOCC]\label{cor:unrestricted}
For $p_e=1/4$ on the four single-pair labels, both blocks in Eq.~\eqref{eq:common} have the state $\hat{\mathds{1}}_4/4$ on every individual pair. At fixed $0<\delta<1/2$, their optimal data-copy costs satisfy
\begin{eqnarray}
T_\LOCC(\hat{\omega}_{\mathrm{ind}},\delta)=\Theta_\delta(2^r),
\quad
T_\LOCC(\hat{\omega}_{\mathrm{com}},\delta)=\Theta_\delta(1),
\quad
(r \ge 2).
\label{eq:unrestricted-cost}
\end{eqnarray}
\end{corollary}
\end{samepage}

\begin{proof}---For independent uniform errors, the block factorises across the two nodes as
\begin{eqnarray}
\hat{\omega}_{\mathrm{ind}} =\left(\frac{\hat{\mathds{1}}_4}{4}\right)^{\otimes r} =\frac{\hat{\mathds{1}}_{A'}}{d}\otimes \frac{\hat{\mathds{1}}_{B'}}{d}, \quad (d=2^r).
\label{eq:local-uniform}
\end{eqnarray}
Each node can prepare its factor locally. Consequently, any protocol using these blocks, including joint local processing of many data copies and blocks, can be simulated by unassisted LOCC. The blocks cannot lower the optimal cost. Conversely, ignoring them recovers the optimal unassisted protocol, so the costs coincide. Proposition~\ref{prop:baseline} gives the first equality in Eq.~\eqref{eq:unrestricted-cost}. In particular, computational-basis measurements on the data attain this order even though the direct Bell record with the uniform resource is uninformative.

The common-error block is an equal mixture of four mutually orthogonal products $\hat{\Phi}_e^{\otimes r}$. Its purity is $1/4$, so $V_{\mathrm{com}}=1/4-4^{-r}\ge3/16$ for $r\ge2$. Theorem~\ref{thm:discrimination} therefore supplies an allowed LOCC protocol with data-copy cost bounded independently of $r$. For the converse, no decision made without input data can beat error $1/2$, because the resource distribution is independent of the hidden hypothesis. At least one data copy is necessary. These upper and lower bounds give the second equality.
\end{proof}

This is the second main result in its strongest form: \emph{identical, maximally mixed individual pair states conceal an exponential separation in the optimal LOCC data-copy cost}. The two conclusions now meet. The excess-purity law explains why the common-error block supports bounded-cost direct readout; the unrestricted LOCC lower bound proves that no alternative distributed measurement can remove the independent source's exponential cost. Every separate link characterization gives the same answer, yet the optimal repetition budgets have different asymptotic orders. The separation therefore persists at the level of the verification task itself. Yang and Chen~\cite{YangChen2004} calculated the distillable entanglement of a family containing this uniform common-error block. Here the constant-copy protocol consumes it directly, without preliminary distillation or identification of the shared error label. That label is redrawn independently for each execution; the protocol does not learn a single persistent error from successive runs.

This advantage does not make the correlated block a freely available classical resource. Although Bell-label uncertainty has a classical description, the corresponding block is a shared quantum state. To clarify the role of entanglement across the nodes, observe that any separable state $\hat{\omega}$ with $\hat{\omega}_A=\hat{\mathds{1}}/d$ has $\tr(\hat{\omega}^2)\le1/d$. Write $\hat{\omega}=\sum_jq_j\hat{a}_j\otimes\hat{b}_j$, with density operators $\hat{a}_j,\hat{b}_j$. Since $0\le\hat{b}_k\le\hat{\mathds{1}}$, their overlaps obey $0\le\tr(\hat{b}_j\hat{b}_k)\le1$. The overlaps on Alice's side are also nonnegative, giving
\begin{eqnarray}
\tr(\hat{\omega}^2) = \sum_{j,k}q_jq_k\tr(\hat{a}_j\hat{a}_k)\tr(\hat{b}_j\hat{b}_k) \le \sum_{j,k}q_jq_k\tr(\hat{a}_j\hat{a}_k) = \tr(\hat{\omega}_A^2) = \frac{1}{d}.
\label{eq:purity-witness}
\end{eqnarray}
Thus, a resource purity asymptotically larger than $1/d$, which gives a superconstant Bell-record improvement over the unassisted benchmark, also witnesses entanglement of the entire block. This is a sufficient entanglement test under the stated marginal condition, not a general interpretation of purity as an entanglement measure. The two sources can agree on every pair marginal and differ in their block entanglement. Moreover, bounded data-copy cost still consumes $r$ auxiliary pairs per execution; preparing and delivering these blocks remains a separate contribution to the implementation cost.

\subsection{A finite-memory noise model} %------------------------------------------------------------------------------------------------------------------------

The common-error construction establishes what correlations can accomplish, but assumes perfect persistence of one hidden label across a block. To examine how the gain changes when this persistence is imperfect, we let the label evolve from pair to pair through a four-state Markov chain. Its next-label distribution depends only on the current label. This retains a compact source description while connecting independent and common errors. The memory here concerns pairs within one block; different executions still receive independent blocks. For four labels $e_i\in\bbF_2^2$, let
\begin{eqnarray}
p(e_1,\ldots,e_r)
=\pi_{e_1}\prod_{i=1}^{r-1}P_{e_i e_{i+1}},
\label{eq:markov}
\end{eqnarray}
where $\pi$ is the column vector of an initial distribution and $P_{ef}$ is the probability of label $f$ following label $e$. Thus $P$ is a stochastic matrix with unit row sums. Let $\odot$ denote entrywise multiplication and $\boldsymbol 1$ the four-dimensional all-one vector.

\begin{proposition}[Markov scores and purities]\label{prop:markov}
For Eq.~\eqref{eq:markov},
\begin{eqnarray}
\tr(\hat{\omega}_p^2) = (\pi\odot\pi)^T(P\odot P)^{r-1}\boldsymbol 1,
\quad
h_p(w) = \pi^T D(w_1)P D(w_2)\cdots P D(w_r)\boldsymbol 1,
\label{eq:transfer}
\end{eqnarray}
where $D(z)=\diag(\chi(z+e))_{e\in\bbF_2^2}$. Both expressions have $O(r)$ evaluation cost.

For the stationary uniform family
\begin{eqnarray}
\pi_e=\frac{1}{4},
\quad
P_c=c I_4+(1-c)J_4/4 \quad (0 \le c \le 1),
\label{eq:pc}
\end{eqnarray}
where $I_4$ is the identity matrix and $J_4$ is the all-one matrix on the four classical labels,
\begin{eqnarray}
V_c=4^{-r}\big[(1+3c^2)^{r-1}-1\big].
\label{eq:markov-v}
\end{eqnarray}
All individual pair states are $\hat{\mathds{1}}/4$. For fixed $c>0$, as $r$ increases,
\begin{eqnarray}
T_\Bell=\Theta_\delta\left(
\left[\frac4{1+3c^2}\right]^{r-1}\right).
\label{eq:markov-cost}
\end{eqnarray}
\end{proposition}

\begin{proof}---Squaring Eq.~\eqref{eq:markov} replaces every initial weight and transition probability by its square. Summing successively over the labels then gives the first transfer expression. For the score, each diagonal matrix $D(w_i)$ inserts the sign associated with the label at position $i$, while each $P$ propagates its probability to the next position. Expanding the matrix product therefore gives $\sum_ep(e)\prod_i\chi(w_i+e_i)$, as required. These sums do not require enumeration of all $4^r$ label strings: four-dimensional matrix-vector multiplication has constant arithmetic cost per site.

For Eq.~\eqref{eq:pc}, the uniform distribution is stationary, so every pair label is uniform. Each row of $P_c$ has one entry $(1+3c)/4$ and three entries $(1-c)/4$. Consequently,
\begin{eqnarray*}
\sum_f(P_c)_{ef}^2
=\left(\frac{1+3c}{4}\right)^2
+3\left(\frac{1-c}{4}\right)^2
=\frac{1+3c^2}{4}.
\end{eqnarray*}
The all-one vector is therefore an eigenvector of $P_c\odot P_c$ with this eigenvalue. Since $\sum_e\pi_e^2=1/4$, the purity is $\frac14[(1+3c^2)/4]^{r-1}$. Subtracting $4^{-r}$ proves Eq.~\eqref{eq:markov-v}. For fixed $c>0$ the first term eventually dominates this subtraction, and Theorem~\ref{thm:discrimination} proves Eq.~\eqref{eq:markov-cost}.
\end{proof}

The transition rule has a simple interpretation: with weight $c$ it preserves the current label, and with weight $1-c$ it draws a uniform label afresh. The actual probability of repeating a label is $(1+3c)/4$, because a fresh draw can also repeat it. At $c=0$ the resource is maximally mixed and the record is uninformative. At $c=1$ one uniform label persists across the block and the sample cost is bounded for $r\ge2$. For fixed $0<c<1$, the cost remains exponential, but its rate changes continuously with the correlations while every one-pair density operator stays unchanged. In particular, fixed $c>1/\sqrt3$ gives an exponent smaller than the unrestricted unassisted benchmark.

The model thus makes the distinction between pair quality and block structure both quantitative and computationally accessible. A source described by an initial distribution and a four-state transition matrix can change the repetition budget substantially without making each observed record exponentially costly to decode. Correlations alone do not guarantee bounded cost, but their persistence specifies how much of the independent-error penalty remains. This compact description also gives concrete meaning to two practical requirements: the criterion should apply to exchange information beyond the two-state promise, and its use should tolerate a calibrated, rather than perfectly known, source.

%==============================================================================================================================

\section{Exchange Estimation and Calibration}\label{sec:estimation}
%==============================================================================================================================

The excess-purity law identifies the cost of reading a promised exchange sector. Its broader role in verification depends on whether the same quantity governs a general exchange expectation and whether the required score can be calibrated with controlled resources. We address these two requirements separately. For an arbitrary joint input $\hat{\rho}$, the target is the exchange expectation $\theta=\tr(\hat{S}\hat{\rho})$, which fixes the populations $(1\pm\theta)/2$ of the two sectors. The issue is whether the same block property controls the cost of resolving those populations. Source uncertainty raises a different question: can the required score be calibrated accurately enough without consuming an exponentially large characterization budget? Keeping these questions distinct connects the discrimination benchmark to a general observable and to an implementable source model.

\subsection{General input states} %------------------------------------------------------------------------------------------------------------------------

The useful simplification acts on the input, not on the supplied resource. Both nodes apply the same randomly chosen unitary to their registers. Since $\hat{S}$ commutes with $\hat{U}\otimes\hat{U}$, every such choice preserves $\theta$; choosing unrelated local unitaries would not have this property in general. Averaging over the shared choice removes input details that are irrelevant to the target observable. This coordinated randomization is the bilateral twirl,

\begin{eqnarray}
\cT(\hat{\rho})
=\int(\hat{U}\otimes\hat{U})\hat{\rho}
(\hat{U}^\dagger\otimes\hat{U}^\dagger)\,d\mu(\hat{U}).
\label{eq:twirl}
\end{eqnarray}
where $\mu$ is the normalized uniform, or Haar, measure on the unitary group. The action of $\hat{U}\otimes\hat{U}$ decomposes into the symmetric and antisymmetric sectors. Haar averaging removes the cross terms and makes the state proportional to the identity within each sector. Their weights remain $\tr(\hat{\Pi}_\pm\hat{\rho})=(1\pm\theta)/2$, because the exchange expectation is preserved. Consequently,
\begin{eqnarray}
\cT(\hat{\rho})
=\frac{1+\theta}{2}\hat{\rho}_+
+\frac{1-\theta}{2}\hat{\rho}_-.
\label{eq:twirled}
\end{eqnarray}
Equivalently, every operator commuting with all $\hat{U}\otimes\hat{U}$ is a linear combination of $\hat{\mathds{1}}$ and $\hat{S}$; normalization and the preserved exchange expectation fix its two coefficients. A continuous ensemble of unitaries is unnecessary. An exact unitary $2$-design, an ensemble reproducing the second moments needed in this average, gives the same twirl~\cite{Dankert2009}. For qubit registers a Clifford construction permits efficient sampling and implementation within each node. The shared unitary is drawn independently for each fresh copy. Shared randomness and local gates therefore suffice, with no additional quantum operation between the nodes.

Thus an arbitrary joint input is reduced to the same two sectors already studied, with their unknown weights carrying the desired value of $\theta$. The noisy measurement channel is unchanged. Write $g_p=h_p-m$ and $a=1-m^2$. The record density for Eq.~\eqref{eq:twirled}, relative to $U$, is
\begin{eqnarray}
f_\theta(w)
&=&\frac{1+\theta}{2}R_+(w)+\frac{1-\theta}{2}R_-(w)\nonumber\\
&=&1+\frac{\theta-m}{a}g_p(w).
\label{eq:density-theta}
\end{eqnarray}
Here the actual record probability is $P_\theta(w)=U(w)f_\theta(w)$. Since $f_\theta$ is a mixture of $R_+$ and $R_-$, it obeys $0\le f_\theta\le4$. More importantly, the unknown input enters only through the coefficient of the centered score $g_p$. Averaging that score can therefore recover $\theta$, with the same excess purity determining the strength of the response. The following matching bounds show that this response fixes the optimal worst-case cost for these records. This minimax cost is the least number of records with which an estimator can meet the required accuracy and confidence for every allowed input.

\begin{theorem}[Matching exchange-estimation bounds]\label{thm:estimation}
Suppose $V_p>0$. From independent twirled Bell records, define
\begin{eqnarray}
\widehat\theta_T
=m+\frac{a}{T V_p}\sum_{t=1}^Tg_p(w_t).
\label{eq:estimator}
\end{eqnarray}
It is unbiased for every joint input state and, for $0<\eps\le1$,
\begin{eqnarray}
\Prob_\theta(\abs{\widehat\theta_T-\theta}\ge\eps)
\le2\exp\left(-\frac{3TV_p\eps^2}{28}\right).
\label{eq:estimation-tail}
\end{eqnarray}
Conversely, any estimator from these complete Bell records which attains error at most $\eps$ with failure probability at most $\delta$ uniformly over joint inputs must, for $0<\eps\le1/4$ and $0<\delta\le1/8$, use
\begin{eqnarray}
T\ge
\frac{3}{256V_p\eps^2}\log\frac1{4\delta}.
\label{eq:estimation-lower}
\end{eqnarray}
Thus, its minimax sample cost is
\begin{eqnarray}
\Theta\left(\frac{\log(1/\delta)}{V_p\eps^2}\right)
\label{eq:minimax-estimation}
\end{eqnarray}
in this parameter range.
\end{theorem}

\begin{proof}---Using $\Exp_U[g_p]=0$ and $\Exp_U[g_p^2]=V_p$ in Eq.~\eqref{eq:density-theta} gives
\begin{eqnarray*}
\Exp_\theta[g_p]
=\Exp_U[f_\theta g_p]
=\frac{\theta-m}{a}V_p.
\end{eqnarray*}
Thus the rescaling in Eq.~\eqref{eq:estimator} restores the desired mean. For one record put $X=m+ag_p/V_p$, so $\Exp_\theta[X]=\theta$. We must control its fluctuations under the actual record distribution, rather than under the reference $U$. Since $f_\theta\le4$, we have $\Exp_\theta[g_p^2]\le4\Exp_U[g_p^2]=4V_p$, and hence
\begin{eqnarray}
\Var_\theta(X)
\le\frac{a^2}{V_p^2}\Exp_\theta[g_p^2]
\le\frac4{V_p}.
\end{eqnarray}
The range length of $X$ is at most $2a/V_p$. Its mean $\theta$ lies within that range, so $\abs{X-\theta}\le2/V_p$. Bernstein's inequality uses both this range bound and the variance bound to control the average of independent scores, yielding
\begin{eqnarray}
\Prob_\theta(\abs{\widehat\theta_T-\theta}\ge\eps) \le 2\exp\left[-\frac{TV_p\eps^2}{8+4\eps/3}\right] \le 2\exp(-3TV_p\eps^2/28).
\end{eqnarray}

For the converse, accurate estimation would also distinguish two inputs whose exchange expectations are sufficiently separated. Choose $\theta_1=2\eps$ and $\theta_0=-2\eps$, which are valid states of the form in Eq.~\eqref{eq:twirled}. An estimate within $\eps$ of either value has the correct sign. Because $\eps\le1/4$, both mixture weights are at least $1/4$, and
\begin{eqnarray*}
f_\theta\ge\frac14(R_++R_-)
=\frac{1-mh_p}{2(1-m^2)}
\ge\frac{1}{2(1+m)}\ge\frac13.
\end{eqnarray*}
Meanwhile, the difference between their record densities is
\begin{eqnarray}
f_{\theta_1}-f_{\theta_0}=\frac{4\eps}{a}g_p.
\end{eqnarray}
Their closeness can be bounded through the relative entropy $\Dkl(P\Vert Q)=\sum_wP(w)\log[P(w)/Q(w)]$. Applying $\log x\le x-1$, using normalization and then $a\ge3/4$, gives
\begin{eqnarray}
\Dkl(P_{\theta_1}\Vert P_{\theta_0}) \le \Exp_U\left[\frac{(f_{\theta_1}-f_{\theta_0})^2}{f_{\theta_0}}\right] \le \frac{48\eps^2V_p}{a^2}
\le\frac{256}{3}\eps^2V_p.
\label{eq:kl}
\end{eqnarray}
For completeness, a test between distributions $P,Q$ has optimal equal-prior error at least $\frac14\exp[-\Dkl(P\Vert Q)]$. Indeed, Jensen's inequality implies their affinity is at least $\exp[-\Dkl(P\Vert Q)/2]$, and Eq.~\eqref{eq:tv-affinity} implies an error at least one quarter of its square. Relative entropy adds for independent copies. An $\eps$-accurate estimator with failure probability $\delta$ gives a sign test for $\theta_1$ and $\theta_0$ with error at most $\delta$. Therefore
\begin{eqnarray}
\delta\ge\frac14\exp[-(256/3)TV_p\eps^2],
\end{eqnarray}
which proves Eq.~\eqref{eq:estimation-lower}. The upper bound follows from Eq.~\eqref{eq:estimation-tail}. Lemma~\ref{lem:transcript} extends the lower bound to both local Bell records. The two Werner mixtures used in this argument are invariant under each bilateral unitary. Retaining the random unitary choices as part of the record therefore cannot evade the lower bound.
\end{proof}

Appendix~\ref{app:exchange-estimation} details the twirl coefficients, the concentration constants, and the two-input lower-bound calculation. The same resource quantity thus survives the removal of the two-state promise. The block contributes the factor $V_p^{-1}$, while resolving an unknown sector population contributes the precision and confidence factors $\eps^{-2}\log(1/\delta)$. The inverse-purity penalty is therefore a property of the information accessible to this readout even when the input has no simple description. Matching bounds make the conclusion decisive: another classical estimator of the same complete records cannot remove that penalty in the worst case.

This statement concerns arbitrary joint inputs and the fixed twirled Bell readout. The lower bound uses correlated Werner mixtures, so it does not claim the same lower bound under a promise restricted to product inputs. For product inputs the same observable measures the overlap of independently prepared states~\cite{Anshu2022}. The construction provides an estimator in that setting as well, while keeping the scope of its optimality explicit.

\subsection{An imperfectly calibrated resource} %------------------------------------------------------------------------------------------------------------------------

A general estimator is useful only if the source information it requires can be trusted. The formula above assumes that the score matches the resource actually delivered. Repetition reduces statistical fluctuations, but it cannot remove a systematic shift caused by processing the data with the wrong noise model. This distinction is especially relevant for correlated blocks, whose full distribution can contain exponentially many probabilities. Knowledge of $p$ is an explicit statistical assumption, and calibration must be assigned its own accuracy requirement.

Let the true distribution be $p$ and the estimated distribution used in the score be $q$. Write $u_e=d^{-2}$ for the uniform probability vector, with Euclidean inner product $\langle x,y\rangle=\sum_ex_ey_e$ and norm $\norm{x}_2=\sqrt{\langle x,x\rangle}$. In particular, $V_q=\norm{q-u}_2^2$. The proposition separates the bias caused by a source mismatch from the fluctuations that additional input copies can suppress.

\begin{proposition}[Calibration bias]\label{prop:calibration}
Let $V_q>0$, $0<\eps\le1$, and $0<\delta<1$. Process data generated with resource $p$ using
\begin{eqnarray}
X_q(w)=m+\frac{a}{V_q}(h_q(w)-m).
\end{eqnarray}
Then,
\begin{eqnarray}
\Exp_{p,\theta}[X_q]-\theta
=(\theta-m)\left[
\frac{\langle p-u,q-u\rangle}{V_q}-1\right],
\label{eq:calibration-exact}
\end{eqnarray}
and
\begin{eqnarray}
\abs{\Exp_{p,\theta}[X_q]-\theta}
\le\frac{(1+m)\norm{p-q}_2}{\sqrt{V_q}}.
\label{eq:calibration-bias}
\end{eqnarray}
Moreover, $\Var_{p,\theta}(X_q)\le4/V_q$. If
\begin{eqnarray}
\norm{p-q}_2
\le\frac{\eps\sqrt{V_q}}{2(1+m)},
\label{eq:calibration-condition}
\end{eqnarray}
then the mean of $T$ independent scores estimates $\theta$ within $\eps$ with failure probability at most $\delta$ whenever
\begin{eqnarray}
T\ge\frac{112}{3V_q\eps^2}\log\frac2\delta.
\label{eq:calibration-t}
\end{eqnarray}
\end{proposition}

\begin{proof}---Applying the translated-sign identity to two different distributions gives
\begin{eqnarray}
\Exp_U[(h_p-m)(h_q-m)]=\langle p-u,q-u\rangle.
\label{eq:cross}
\end{eqnarray}
Inserting the true density from Eq.~\eqref{eq:density-theta} proves Eq.~\eqref{eq:calibration-exact}. The deviation from the correctly calibrated case is isolated by
\begin{eqnarray*}
\langle p-u,q-u\rangle-V_q=\langle p-q,q-u\rangle.
\end{eqnarray*}
Cauchy--Schwarz, $\norm{q-u}_2=\sqrt{V_q}$, and $\abs{\theta-m}\le1+m$ then give Eq.~\eqref{eq:calibration-bias}. The true density is at most four, so the variance proof in Theorem~\ref{thm:estimation} applies with $q$ in the score and $p$ in the density. The score range still has length at most $2/V_q$. Condition~\eqref{eq:calibration-condition} allocates at most $\eps/2$ of the error to bias. Bernstein's bound around the score's true mean, also with tolerance $\eps/2$, controls the remaining fluctuations. Adding the two errors proves Eq.~\eqref{eq:calibration-t}.
\end{proof}

Calibration and repetition therefore solve different parts of the problem. A larger data budget cannot compensate for an uncontrolled bias. The sufficient calibration tolerance tightens as $V_q$ decreases because the rescaling that restores a weak signal also amplifies model error. Conversely, once the bias is controlled, the required data budget retains the inverse-purity dependence. This is an accuracy target for characterization, not a claim that every correlated distribution is easy to learn: a general block still has up to $d^2-1$ independent probabilities. A compact source model is needed to turn the target into an efficient calibration procedure.

\subsection{Learning a Markov correlation parameter} %------------------------------------------------------------------------------------------------------------------------

The finite-memory family supplies such a model. Its pair marginals alone do not reveal the correlations, but a single parameter specifies how errors persist across a block. Rather than reconstructing the full distribution, we estimate this parameter and ask whether the original discrimination advantage survives that learning step. The guarantee here concerns discrimination of the two Werner inputs; the preceding bias bound separately gives an accuracy target for general exchange estimation.

For Eq.~\eqref{eq:pc}, let $p_c$ denote the block distribution. The probability that independent blocks drawn at parameter values $c$ and $c'$ have the same full label is
\begin{eqnarray}
\sum_ep_c(e)p_{c'}(e)
=\frac14\left[\frac{1+3cc'}4\right]^{r-1}.
\label{eq:markov-cross}
\end{eqnarray}
This follows by the transfer calculation in Proposition~\ref{prop:markov}, now with $P_c\odot P_{c'}$. Its excess over the uniform collision value determines the mean signal retained by a score calibrated at $c'$ when the true source parameter is $c$. It therefore connects parameter accuracy directly to decoding performance.

The decoder uses averages within an odd number of independent groups of records and takes the sign of their median, equivalently a majority of the group signs. This median-of-means construction needs only a controlled mean and variance. A sufficient calibration accuracy is of order $1/r$: it shrinks with block size, yet can be attained using polynomially many auxiliary pairs.

\begin{proposition}[Calibration with a finite-memory source]\label{prop:markov-calibration}
Fix $c\in(0,1]$ and a constant $\kappa>0$. Suppose $\abs{c'-c}\le\kappa/r$ and $c'\in[0,1]$. For all sufficiently large $r$, an explicitly budgeted median-of-means sign decoder based on $h_{p_{c'}}-m$ discriminates the true hypotheses with
\begin{eqnarray}
T=O_{c,\kappa}\left(V_c^{-1}\log\frac1\delta\right)
\label{eq:markov-robust}
\end{eqnarray}
independent data blocks. A separate calibration of
\begin{eqnarray}
L=O_\kappa\left(r\log\frac1\eta\right)
\label{eq:markov-calibration}
\end{eqnarray}
link blocks supplies such a $c'$ with probability at least $1-\eta$. Each calibration block provides $r-1$ transition statistics, so the total number of calibration pairs is $O_\kappa(r^2\log(1/\eta))$. Calibration and data blocks are counted separately.
\end{proposition}

\begin{proof}---Put $V'=V_{c'}$ and
\begin{eqnarray}
C=\sum_ep_c(e)p_{c'}(e)-m^2.
\end{eqnarray}
The score $f=h_{p_{c'}}-m$ has mean $sC/(1+sm)$ under the true input $\hat{\rho}_s$, by Eq.~\eqref{eq:cross}, and variance at most $4V'$ because its true record density is at most four. For $c$ fixed and the stated neighbourhood, $c'$ is positive for all sufficiently large $r$, and the subtracted $m^2$ is negligible in $V_c,V'$ and $C$. From Eq.~\eqref{eq:markov-cross},
\begin{eqnarray}
\frac{V_cV'}{C^2} &=& O\left( \left[\frac{(1+3c^2)(1+3c'^2)}{(1+3cc')^2}\right]^{r-1} \right) = O\left(\left[1+\frac{3(c-c')^2}{(1+3cc')^2}\right]^{r-1}\right) = O_{c,\kappa}(1).
\label{eq:robust-ratio}
\end{eqnarray}
The constants are uniform over the stated neighbourhood. This ratio shows that the mismatched score retains a useful signal relative to its variance. It does not yet specify an executable budget, because $C$ contains the unknown true parameter. To choose the budget from the calibration output alone, put $c_{\mathrm{lo}}=\max\{0,c'-\kappa/r\}$ and
\begin{eqnarray}
C_{\mathrm{lo}}
=\frac14\left[\frac{1+3c_{\mathrm{lo}}c'}4\right]^{r-1}-4^{-r}.
\end{eqnarray}
On the calibration event, $c_{\mathrm{lo}}\le c$ and $C_{\mathrm{lo}}\le C$. For fixed $c>0$ and all sufficiently large $r$, $C_{\mathrm{lo}}>0$. Moreover, $0\le c-c_{\mathrm{lo}}\le2\kappa/r$ and
\begin{eqnarray}
\frac{1+3cc'}{1+3c_{\mathrm{lo}}c'}\le1+\frac{6\kappa}{r}.
\end{eqnarray}
Combining this bound with Eq.~\eqref{eq:robust-ratio} gives $V_cV'/C_{\mathrm{lo}}^2=O_{c,\kappa}(1)$. The subtracted $4^{-r}$ terms change this comparison by at most a constant for sufficiently large $r$. If $C_{\mathrm{lo}}\le0$, the procedure reports an inconclusive calibration instead of selecting a test budget.

Divide the data into independent groups of size at least $144V'/C_{\mathrm{lo}}^2$. The magnitude of either score mean is at least $2C/3$, while averaging a group divides the variance by its size. Chebyshev's inequality therefore bounds the probability of a wrong group sign by $1/16$. The groups are independent, so a majority of $O(\log(1/\delta))$ signs reduces the error to at most $\delta$. The preceding bound on $V_cV'/C_{\mathrm{lo}}^2$ gives Eq.~\eqref{eq:markov-robust}. All quantities used to choose the budget are calculated from the calibration output and its confidence radius.

The calibration data can be obtained without consuming any verification input. Measure both halves of every resource pair in the $\hat{X}$ basis and multiply their two outcomes. A Bell state with label $(a_i,b_i)$ is an eigenstate of $\hat{X}\otimes\hat{X}$ with eigenvalue $(-1)^{b_i}$, so this within-pair product is $s_i=(-1)^{b_i}$. Translation invariance of Eq.~\eqref{eq:pc} gives $e_{i+1}=e_i+\Delta_i$, where the increments $\Delta_i$ are independent, with probabilities $(1+3c)/4$ for zero and $(1-c)/4$ for each other label. Hence $Z_i=s_i s_{i+1}=(-1)^{b_i+b_{i+1}}$ depends only on the second bit of $\Delta_i$. The $r-1$ variables $Z_i$ are therefore independent and have mean $c$. Their independence follows from the independent increments, even though neighbouring products share a measured pair outcome. With $L$ independent calibration blocks, their overall average $\overline Z$ therefore satisfies
\begin{eqnarray}
\Prob(\abs{\overline Z-c}>\kappa/r)
\le2\exp[-L(r-1)\kappa^2/(2r^2)].
\end{eqnarray}
Clipping $\overline Z$ to $[0,1]$ cannot increase its distance from $c$. Taking $L\ge[2r^2/((r-1)\kappa^2)]\log(2/\eta)$ proves Eq.~\eqref{eq:markov-calibration} for $r\ge2$. The conditional error on the calibration event is at most $\delta$, giving an overall failure probability of at most $\eta+\delta$.
\end{proof}

The essential conclusion is that the correlation advantage survives the need to learn the source. Although the block has exponentially many possible labels, this family requires only one correlation parameter, and local measurements of separate calibration blocks supply a sufficient inverse-linear accuracy. For fixed $c>1/\sqrt3$, polynomially many calibration pairs retain the exponential data-copy improvement over Proposition~\ref{prop:baseline} on the stated calibration event. Thus the improvement is not predicated on reconstructing an exponentially large probability table.

At $c=1$, the verification data budget remains bounded for fixed $\delta$, while the sufficient calibration budget at fixed confidence is polynomial in $r$. This closes the source-knowledge gap for the structured discrimination task, but also identifies exactly what must be paid for: calibration consumes auxiliary blocks, and each data execution consumes another block. The statistical advantage can survive characterization without making the total supply cost independent of size. The resulting data and calibration budgets provide the inputs for a physical resource comparison.

%==============================================================================================================================
\section{Resource Accounting}\label{sec:resources}
%==============================================================================================================================

The excess-purity law supplies the statistical part of a design principle: it sets the data budget of the specified readout, while the estimation and calibration results establish how the block's information can be used and characterized. An application must also obtain the block and process its records. The decisive practical question is therefore whether saving input preparations still saves verification time after supply and calibration are included. We address this question for Werner discrimination, whose fixed-error data budget provides a direct comparison with the unassisted protocol. Separating data copies, auxiliary pairs, memory, and processing turns the statistical advantage into a criterion for choosing a source and an implementation.

\begin{table*}[t]
\centering
\setlength{\tabcolsep}{15pt}
\begin{tabular}{lcc}
\toprule
Measurement and supplied resource & Data copies $T$ & Link pairs consumed\\
\midrule
Central exchange measurement & $1$ & $0$\\
Optimal unassisted LOCC & $\Theta_\delta(2^r)$ & $0$\\
Direct readout with a perfect block & $1$ & $r$\\
Direct readout with independent isotropic pairs & $\Theta_\delta\bigl([4/(1+3v^2)]^r\bigr)$ & $rT$\\
Direct readout with a common-error block & $\Theta_\delta(1)$ & $rT$\\
\bottomrule
\end{tabular}
\caption{Resources for discriminating the Werner states at fixed error. $T$ counts data copies. The direct-readout rows count one block per copy, with fixed visibility $v>0$ for independent pairs and fixed single-pair purity $1/4\le\gamma<1$ for common errors ($r\ge2$).}
\label{tab:resources}
\end{table*}

Table~\ref{tab:resources} gives the data copies and link pairs consumed during the data runs. Its most striking entry is the bounded data-copy cost for common errors, but each of those executions still consumes a block of $r$ auxiliary pairs. Calibration consumes separate blocks without consuming copies of the input being tested. Thus a saving in data preparation and a saving in network supply are different statements; both must be counted when assessing a source.

For one direct-readout execution, the data consume one joint copy, the link consumes one $r$-pair block, and the classical record has $4r$ raw bits, or $2r$ bits after the two records are combined. These bits describe the measurement record, separately from heralding and device-control traffic. With sequential supply, node working memory is $r+1$ qubits: each node holds its data register and reuses one link-qubit slot as successive pairs arrive. Product, common-error, and four-state Markov scores require $O(r)$ arithmetic operations per record. If their parameters are rational numbers with polynomial bit descriptions, the products and fixed-dimensional transfer calculations can be carried out exactly with polynomial bit cost. Logarithmic or scaled representations can also be used numerically. For a general correlated distribution, evaluating the score can require an exponentially large table of probabilities.

These structured models therefore make the statistical gain compatible with manageable measurement and decoding costs. Knowing the purity of a general correlated resource, however, does not by itself provide an efficient way to evaluate its score. The link column also counts physical qubit pairs, not units of perfect entanglement; their entanglement content depends on the delivered block state. A source comparison must consequently account for how that state is prepared and delivered, including the correlations responsible for its usefulness.

\subsection{Heralded supply and verification time} %------------------------------------------------------------------------------------------------------------------------

The relevant tradeoff is between the information gained per block and the time spent obtaining and using it. To make this comparison quantitative, we specify how a delivered block is supplied. Heralded entanglement generation supplies a natural interface between a quantum link and a distributed application~\cite{Dahlberg2019}: a success signal tells the application when a pair is available. Each attempt succeeds independently with probability $\zeta_p\in(0,1]$, and failed attempts are repeated. The $r$ successful pairs have the block distribution $p$ in Eq.~\eqref{eq:resource}, independently of the input and of the waiting and heralding records. Different blocks are independent. Thus $p$ describes successfully delivered blocks, and waiting for them does not reveal extra information about their hidden labels. Waiting-dependent decoherence must either be suppressed or included in a separately justified delivered-state model.

Consider a serial schedule with protected memories during supply. One attempt, including its herald, takes time $\tau_{\mathrm{a}}(r)$. Additional source preparation, including the preparation of block correlations, takes mean time $\tau_{\mathrm{s}}(p,r)$. This duration is independent of the input, the delivered Bell labels, and all measurement records. The operations other than supply in a data execution take total time $\tau_{\mathrm{B}}(p,r)>0$, including input acquisition, local measurement, reporting, and decoding. Calibration takes time $\tau_{\mathrm{cal}}(p,r)$ per supplied block. Successful pairs may be consumed as they are supplied. The schedule permits interleaving but adds the charged durations serially, without subtracting time saved by parallel operations. The times and success probabilities may depend on $r$ and on the source, including its cost of preparing correlations. Internal source resources remain separate from node working memory.

For fixed data and calibration budgets, the same supply process must provide both sets of blocks. The following accounting keeps their common delivery cost explicit while distinguishing what is done with each delivered block.

\begin{proposition}[Cost of heralded supply]\label{prop:supply-cost}
For fixed budgets of $T$ data blocks and $L$ calibration blocks, the number $N_{\mathrm{att}}$ of link attempts satisfies
\begin{eqnarray}
\Exp[N_{\mathrm{att}}]=\frac{r(T+L)}{\zeta_p}.
\label{eq:supply-attempts}
\end{eqnarray}
Put
\begin{eqnarray}
b_p(r)=\frac{r\tau_{\mathrm{a}}(r)}{\zeta_p}+\tau_{\mathrm{s}}(p,r).
\label{eq:block-time}
\end{eqnarray}
The expected duration $\mathcal D_p$ of this schedule is
\begin{eqnarray}
\Exp[\mathcal D_p] = T[\tau_{\mathrm{B}}(p,r)+b_p(r)] + L[\tau_{\mathrm{cal}}(p,r)+b_p(r)].
\label{eq:verification-time}
\end{eqnarray}
For known $p$, $L=0$, $V_p>0$, and fixed $\delta\in(0,1/2)$, the least expected duration obtained by choosing a fixed number of Bell records is
\begin{eqnarray}
D_\Bell(p,\delta)
=\Theta_\delta\left(\frac{\tau_{\mathrm{B}}(p,r)+b_p(r)}{V_p}\right).
\label{eq:time-law}
\end{eqnarray}
\end{proposition}

\begin{proof}---The number of attempts needed for one success is geometric. Its mean can be written as the sum of the probabilities that successive attempts are needed:
\begin{eqnarray*}
\sum_{k=1}^{\infty}(1-\zeta_p)^{k-1}=\frac1{\zeta_p}.
\end{eqnarray*}
There are $r(T+L)$ required successes, so linearity of expectation proves Eq.~\eqref{eq:supply-attempts}. The expected supply time for each block is therefore $b_p(r)$. Adding the data-processing time for each of the $T$ data blocks and the calibration time for each of the $L$ calibration blocks gives Eq.~\eqref{eq:verification-time}.

For known $p$ and $L=0$, every data execution has the same expected duration $\tau_{\mathrm{B}}+b_p$. The heralding record is independent of the delivered Bell labels and supplies no additional hypothesis information. Theorem~\ref{thm:discrimination} therefore bounds the required fixed number of data records above and below by constant multiples of $V_p^{-1}$. Multiplication by the expected duration per execution proves Eq.~\eqref{eq:time-law}.
\end{proof}

Eq.~\eqref{eq:time-law} is the point at which a statistical resource criterion becomes an implementation criterion. A block reduces the repetition count through $V_p$, while its supply and use set the duration of each repetition. Their ratio determines the time scale. The optimization is over the fixed number of records in this serial Bell schedule, with all classical processing allowed; it is not a claim of time optimality among all distributed implementations.

The same model gives a finite-size comparison with the unassisted protocol, without relying only on asymptotic exponents. For known $p$, choose
\begin{eqnarray}
n_{\mathrm{B}} = \left\lceil\frac{2}{V_p}\log\frac{1}{2\delta}\right\rceil,
\quad
n_{\mathrm{L}} = \left\lceil \frac{\log(1/(2\delta))}{\log((d+1)/(d-1))} \right\rceil.
\label{eq:time-budgets}
\end{eqnarray}
The first budget is sufficient by Eq.~\eqref{eq:upper-t}. The second follows by solving the exact unassisted error formula in Eq.~\eqref{eq:locc-error} for the smallest integer copy count, and is attained by the computational-basis protocol. If one execution of that reference implementation takes time $\tau_{\mathrm{L}}(r)$, including the same input-acquisition model, then
\begin{eqnarray}
n_{\mathrm{B}}[\tau_{\mathrm{B}}(p,r)+b_p(r)]
<n_{\mathrm{L}}\tau_{\mathrm{L}}(r)
\label{eq:time-comparison}
\end{eqnarray}
is a sufficient condition for the Bell schedule to attain the prescribed error with a smaller expected duration. This compares the total cost of obtaining the required evidence, including any extra time per assisted execution. The comparison uses the two specified serial schedules. Parallel supplies or different assisted measurements would have their own time budgets.

This comparison supplies a concrete use for block characterization. For source selection at fixed error, Eq.~\eqref{eq:time-law} gives the scale $V_p/[\tau_{\mathrm{B}}(p,r)+b_p(r)]$: the excess purity must be assessed per unit time needed to obtain and use the block. The dimension-independent factors in this inverse time scale matter when comparing sources of similar performance at finite size. The independent and common-error sources make the consequence particularly sharp. Write $s_j(r)=\tau_{\mathrm{B}}(p_j,r)+b_{p_j}(r)$ for these sources in Eq.~\eqref{eq:common}. For fixed $1/4<\gamma<1$,
\begin{eqnarray}
\frac{D_\Bell(p_{\mathrm{com}},\delta)}
{D_\Bell(p_{\mathrm{ind}},\delta)}
=\Theta_\delta\left(\frac{s_{\mathrm{com}}(r)}{s_{\mathrm{ind}}(r)}\gamma^r\right).
\label{eq:source-selection}
\end{eqnarray}
Indeed, Eq.~\eqref{eq:common-v} gives $V_{\mathrm{ind}}/V_{\mathrm{com}}=\Theta(\gamma^r)$. Thus, in this known-source comparison, the common-error source remains faster by an unbounded factor precisely when $s_{\mathrm{com}}/s_{\mathrm{ind}}=o(\gamma^{-r})$. Any polynomial relative preparation penalty preserves an exponential time separation. The statistical advantage is therefore strong enough to tolerate a substantial cost of preparing correlations; it does not require the two sources to have identical delivery times. The condition also states where that advantage can be lost if the more informative source is too costly to use.

For independent isotropic links, polynomial time overhead per execution relative to $\tau_{\mathrm{L}}$ preserves the exponential improvement over the reference protocol when $v>1/\sqrt3$. For fixed $0<v<1$, parity-only processing uses the same measurements and resource blocks as full-record processing. The gap in Eq.~\eqref{eq:parity-gap} thus gives an exponential time penalty if the per-execution duration of full-record processing is at most polynomially larger than that of parity-only processing. This comparison isolates a gain from retaining the full classical record without changing the supplied quantum resource.

Calibration completes the comparison when the source parameters must themselves be learned. It contributes the separate term in Eq.~\eqref{eq:verification-time}; reducing the data budget cannot remove it. In the Markov model, Proposition~\ref{prop:markov-calibration} gives $L=O_\kappa(r\log(1/\eta))$. On successful calibration, its chosen data budget has the stated $O(V_c^{-1}\log(1/\delta))$ scaling, under that proposition's fixed-parameter and sufficiently large-$r$ conditions. The attempt and duration formulas apply conditionally to the chosen budget when supply and preparation durations are independent of the calibration records. At fixed error and calibration confidence, if both $[\tau_{\mathrm{B}}+b_p]/\tau_{\mathrm{L}}$ and $[\tau_{\mathrm{cal}}+b_p]/\tau_{\mathrm{L}}$ are polynomially bounded, the exponential advantage persists for fixed $c>1/\sqrt3$ on successful calibration.

The error and time guarantees have different scopes. Combining calibration failure with conditional discrimination error gives unconditional error at most $\eta+\delta$. A failed calibration, however, can select a data budget not controlled by the successful-calibration bound. No unconditional runtime bound is inferred for that budget. At $c=1$, the required number of calibration blocks remains polynomial even though the data budget is bounded at fixed error. The advantage concerns the expensive input copies, while source characterization remains an explicit part of the implementation.

\subsection{Local faults and scope} %------------------------------------------------------------------------------------------------------------------------

The budgets above use ideal local operations. A source-selection criterion must also identify which device imperfections can be incorporated into the information budget. We examine faults that add independent noise to the recorded labels. Local stochastic Pauli faults in a Clifford Bell-measurement circuit can propagate to bit flips at the final readout. Suppose they induce additive shifts $(\xi_A,\xi_B)$ independent of the input, the original resource label, and the ideal measurement outcomes, and let $q$ be the law of $\xi_A+\xi_B$. The observed combined label is then $w+\xi_A+\xi_B$, so the resource error and the additional label error add. Their resulting distribution is the convolution $(p*q)_g=\sum_ep_eq_{g+e}$, with addition in $\cG$. Conditional on the shifts, the first local record remains uniform and independent of the combined label for each of the Werner inputs. Thus the same sufficient-record reduction applies with $p*q$ and the effective resource
\begin{eqnarray}
\hat{\omega}_{\mathrm{eff}}=\sum_e(p*q)_e\hat{\Phi}_e.
\end{eqnarray}

For independent isotropic link and label noise with visibilities $v_i$ and $u_i$, respectively, the replacement is $v_i\mapsto v_iu_i$ in Eq.~\eqref{eq:independent}. This follows directly on the one-pair label space. Write its isotropic distribution as $p_v=v\delta_0+(1-v)\nu$, where $\delta_0$ is concentrated on label zero and $\nu$ is uniform. Convolution with $\delta_0$ leaves a distribution unchanged, whereas convolution with $\nu$ makes it uniform. Hence $p_v*p_u=p_{vu}$.

It is therefore the purity of the effective error state that enters the sample law: link characterization and local readout quality jointly determine the information available to the decoder. Coherent, non-Pauli, or data-dependent faults require a separate analysis. Within the stated model, delivered block statistics, retained records, calibration, and execution costs now enter a single operational comparison. The design criterion is to identify the information that the implemented measurement preserves and weigh it against the resources required to obtain it.

%==============================================================================================================================
\section{Discussion}\label{sec:discussion}
%==============================================================================================================================

We asked how the noise in an auxiliary quantum resource determines the number of data copies needed to recover exchange information at separated processors. The analysis addressed this question using local Bell measurements and a fresh supplied block for each copy of the joint input. Following the complete measurement records reduced the problem to a classical statistical one whose signal is fixed by the block's Bell-error distribution. The first main result identifies the variance of the measurement score under the uniform reference with a property of the supplied quantum state: its whole-block purity above the fully mixed value. For calibrated Bell-diagonal resources, matching upper and lower bounds turn this excess purity into an operational law: when it is nonzero, its inverse determines the fixed-error discrimination cost of the specified readout, with constants independent of register size and noise distribution. When the block is fully mixed, the Bell records are uninformative, but the processors can still discard the auxiliary resource and use the unassisted local protocol. 

The second main result establishes an exponential separation that remains invisible even to complete characterization of every individual link. In the independent uniform-error source, each pair brings a new hidden error and the auxiliary block provides no assistance. In the common-error source, one hidden label describes the entire block. Only four Bell-label strings remain possible, however many pairs the block contains, instead of exponentially many independent possibilities. Every individual pair has exactly the same maximally mixed state in both cases, yet the optimal LOCC data-copy cost changes from exponential growth to a bound independent of register size. Direct Bell readout already attains the latter scaling without preliminary entanglement distillation. The contrast is therefore a limitation of separate link characterization, and it survives optimization of the distributed measurement itself. It does not imply that classical correlations alone supply the missing quantum resource: the two sources can differ in entanglement across the processors when their full blocks are considered. Our contribution gives this distinction a precise operational meaning for exchange verification by relating it to the information in accessible measurement records. This also explains why preserving those records is part of resource design: a premature reduction to an exchange-parity bit can lose an exponential advantage already available from the same measurements. The two results have distinct scopes: the excess-purity law governs the fixed Bell readout with arbitrary classical processing, while the uniform-source separation holds under unrestricted LOCC.

Coordinated local randomization preserves the exchange expectation and extends the excess-purity law to arbitrary joint states, with matching bounds for the worst-case estimation cost. The finite-memory model connects these cases while keeping the description and decoding manageable, and the calibration analysis quantifies the accuracy with which its correlations must be learned. This matters because knowledge of an arbitrary correlated resource can itself require an exponentially large description. The analysis also distinguishes the number of data copies from the auxiliary pairs, node memory, classical processing, and calibration resources. In particular, the calibration blocks are distinct from the input copies used for verification, so a bounded data budget at strong correlations does not remove the need to characterize the supplied source. Under the stated supply model, these contributions translate into an explicit verification-time budget that includes the preparation of correlations. The treatment of independent stochastic Pauli readout faults shows how the same framework accommodates a specified class of local imperfections through an effective error distribution. Taken together, these results connect the statistical information retained by a distributed measurement to the resources required for its implementation, with the measurement model and source assumptions kept explicit.

For quantum networks, the resulting design principle is to characterize delivered blocks, retain the useful measurement information, and compare resource choices against the full verification budget. A symmetry check on a distributed entanglement source provides a concrete example: link services with similar individual pair states should be compared through their correlations and the time and calibration effort needed to exploit them. This makes the sampling requirement an explicit consideration in choosing a network service. The finite-memory model shows how such a comparison can remain tractable without reconstructing an arbitrary many-pair state. The resulting diagnostic concerns exchange symmetry, with broader state certification requiring additional observables. Extending comparable resource criteria to those observables, to other local measurement schemes, and to sources with memory across executions offers a path toward verification methods designed jointly with the quantum networks they serve.

%==============================================================================================================================

\begin{acknowledgments}
This work was supported by the Korean ARPA-H Project through the Korea Health Industry Development Institute, funded by the Ministry of Health \& Welfare, Republic of Korea (RS-2025-25456722). Additional support was provided by the Ministry of Trade, Industry and Resources, Korea, under the Industrial Technology Infrastructure Program (RS-2024-00466693), and by the Institute of Information and Communications Technology Planning and Evaluation grant funded by the Korean government (RS-2019-II190003). This work was also supported by Korea Institute of Science and Technology Information (KISTI) ((KISTI)K26L1M3C5-01). We acknowledge the Yonsei University Quantum Computing Project Group for providing support and access to the Quantum System One, which is operated at Yonsei University.
\end{acknowledgments}

%==============================================================================================================================
\appendix

\section{Bell-state identities and the local measurement contraction}\label{app:bell-calculations}

This appendix expands the contraction used in Lemma~\ref{lem:transcript}, including its normalization and transpose conventions. With the Pauli convention in Eq.~\eqref{eq:bell}, the matrices $\hat{W}_u$ are real. For $u=(a,b)$ and $v=(c,f)$, their multiplication and transpose rules are
\begin{eqnarray}
\hat{W}_u\hat{W}_v=(-1)^{b\cdot c}\hat{W}_{u+v},
\quad
\hat{W}_u^T=\chi(u)\hat{W}_u,
\quad
\tr(\hat{W}_u)=d\,{\mathds{1}}\{u=0\}.
\label{eq:app-pauli-rules}
\end{eqnarray}
The last identity holds because every nonzero label has at least one traceless tensor factor. The familiar transpose identity follows directly by expanding $\ket{\Phi_0}$: for any operator $\hat{A}$ on one register,
\begin{eqnarray}
(\hat{A}\otimes\hat{\mathds{1}})\ket{\Phi_0}
&=&d^{-1/2}\sum_{i,j} A_{ji}\ket{j}\ket{i}
=(\hat{\mathds{1}}\otimes\hat{A}^{T})\ket{\Phi_0},\nonumber\\
\hat{S}\ket{\Phi_u}
&=&(\hat{W}_u\otimes\hat{\mathds{1}})\ket{\Phi_0}
=\chi(u)\ket{\Phi_u},
\label{eq:app-transpose-swap}
\end{eqnarray}
where $A_{ji}=\bra{j}\hat{A}\ket{i}$ and every computational-basis index runs from $0$ to $d-1$.

For fixed input and resource labels $x,e$, define the local-measurement amplitude
\begin{eqnarray}
\mathcal A_{\alpha,\beta}^{x,e}
&=&\bigl(\bra{\Phi_\alpha}_{AA'}\otimes\bra{\Phi_\beta}_{BB'}\bigr)
\bigl(\ket{\Phi_x}_{AB}\otimes\ket{\Phi_e}_{A'B'}\bigr)\nonumber\\
&=&\frac{1}{d^2}\sum_{i,j,k,l}
(\hat{W}_\alpha)_{ki}(\hat{W}_\beta)_{lj}(\hat{W}_x)_{ji}(\hat{W}_e)_{lk}\nonumber\\
&=&\frac{1}{d^2}\tr\!\left(
\hat{W}_\alpha^{T}\hat{W}_e^{T}\hat{W}_\beta\hat{W}_x\right).
\label{eq:app-bell-contraction}
\end{eqnarray}
Here $(\hat{W}_u)_{ji}=\bra{j}\hat{W}_u\ket{i}$; complex conjugation of the two Bell bras does not alter these real entries. The prefactor is $d^{-2}$ because four Bell vectors each contribute $d^{-1/2}$. By Eq.~\eqref{eq:app-pauli-rules}, the matrix inside the trace is $\hat{W}_{\alpha+e+\beta+x}$ up to a sign. Its trace vanishes unless $\alpha+\beta=x+e$, and otherwise has magnitude $d$. Thus the nonzero amplitude has magnitude $d^{-1}$, whereas its probability is $d^{-2}$:
\begin{eqnarray}
\bigl|\mathcal A_{\alpha,\beta}^{x,e}\bigr|^2
=d^{-2}{\mathds{1}}\{\alpha+\beta=x+e\}.
\label{eq:app-contraction-probability}
\end{eqnarray}
For each $x,e$, choosing any of the $d^2$ labels $\alpha$ determines exactly one allowed $\beta$, so these probabilities sum to one.

Averaging over $q_s(x)$ from Eq.~\eqref{eq:signal-label} and the resource probabilities gives
\begin{eqnarray}
\Prob_s(\alpha,\beta)
&=&d^{-2}\sum_{x,e}q_s(x)p_e
{\mathds{1}}\{\alpha+\beta=x+e\}\nonumber\\
&=&d^{-2}\sum_e p_eq_s(w+e)
=d^{-2}P_s(w), 
\label{eq:app-record-average}
\end{eqnarray}
where $w=\alpha+\beta$. Summing over the $d^2$ choices of $\alpha$ recovers $P_s(w)$ without any additional factor. Moreover, whenever $P_s(w)>0$, $\Prob_s(\alpha\mid w)=d^{-2}$ is independent of $s$. This proves explicitly why keeping $w$ preserves all hypothesis information in the complete local record.

\section{Statistical steps in the excess-purity law}\label{app:statistical-calculations}

This appendix expands the pointwise bounds in Lemma~\ref{lem:affinity} and the testing identities in Theorem~\ref{thm:discrimination}. The variance $V_p=\Exp_U[(h_p-m)^2]$ is taken under the uniform reference $U$, whereas the observed records follow $P_+$ or $P_-$. Comparing their densities relative to $U$ connects these two descriptions.

\subsection{From score variance to affinity}

For a fixed record write $h=h_p(w)$ and $R_\pm=(1\pm h)/(1\pm m)$. Define the nonnegative denominator
\begin{eqnarray}
D(h)=\left(\sqrt{\frac{1+h}{1+m}}+\sqrt{\frac{1-h}{1-m}}\right)^2.
\label{eq:app-affinity-denominator}
\end{eqnarray}
The upper bound used in the main text follows by applying Cauchy--Schwarz to the vectors $(\sqrt{1+h},\sqrt{1-h})$ and $((1+m)^{-1/2},(1-m)^{-1/2})$. For the lower bound, the cross term in the square is nonnegative. Hence
\begin{eqnarray}
D(h)&\le&[(1+h)+(1-h)]\left[\frac1{1+m}+\frac1{1-m}\right]
=\frac4{1-m^2},\nonumber\\
D(h)&\ge&R_++R_-=\frac{2(1-mh)}{1-m^2}
\ge\frac2{1+m}>0.
\label{eq:app-denominator-bounds}
\end{eqnarray}
Here $-1\le h\le1$ and $0<m\le1/2$. Since $R_+-R_-=2(h-m)/(1-m^2)$, rationalizing the square-root difference and substituting Eq.~\eqref{eq:app-denominator-bounds} gives
\begin{eqnarray}
\frac{(h-m)^2}{1-m^2}
\le(\sqrt{R_+}-\sqrt{R_-})^2
\le\frac{2(1+m)(h-m)^2}{(1-m^2)^2}.
\label{eq:app-pointwise-affinity}
\end{eqnarray}
Both $R_\pm$ have $U$-mean one, so the middle expression has mean $2(1-\mathcal B_p)$. Averaging therefore yields
\begin{eqnarray}
\frac{V_p}{1-m^2}
\le2(1-\mathcal B_p)
\le\frac{2(1+m)V_p}{(1-m^2)^2}
\le\frac{16}{3}V_p.
\label{eq:app-averaged-affinity}
\end{eqnarray}
The last constant follows directly from $2(1+m)\le3$ and $(1-m^2)^2\ge9/16$. Together with $(1-m^2)^{-1}\ge1$, this gives Eq.~\eqref{eq:affinity-bounds}, including score values at the endpoints $h=\pm1$.

\subsection{From affinity to optimal testing error}

For any two distributions $P,Q$ on the same finite set, let $\psi(w)\in[0,1]$ be the probability of declaring $P$ after observing $w$. Its equal-prior error is
\begin{eqnarray}
P_{\mathrm{err}}(\psi)
&=&\frac12\sum_w\{P(w)[1-\psi(w)]+Q(w)\psi(w)\},\nonumber\\
\min_\psi P_{\mathrm{err}}(\psi)
&=&\frac12\sum_w\min\{P(w),Q(w)\}
=\frac{1-\TV(P,Q)}2.
\label{eq:app-bayes-error}
\end{eqnarray}
Each term is minimized by choosing the more probable hypothesis; randomization cannot improve it. Put $\mathcal B(P,Q)=\sum_w\sqrt{P(w)Q(w)}$. The factorization $P-Q=(\sqrt P-\sqrt Q)(\sqrt P+\sqrt Q)$ gives
\begin{eqnarray}
\TV(P,Q) &\le&\frac12 \left[\sum_w(\sqrt{P(w)}-\sqrt{Q(w)})^2\right]^{1/2} \left[\sum_w(\sqrt{P(w)}+\sqrt{Q(w)})^2\right]^{1/2} \nonumber\\
	&=& \frac12\sqrt{[2-2\mathcal B(P,Q)][2+2\mathcal B(P,Q)]} \nonumber \\
	&=& \sqrt{1-\mathcal B(P,Q)^2}.
\label{eq:app-tv-affinity-detail}
\end{eqnarray}
Also $\min\{P(w),Q(w)\}\le\sqrt{P(w)Q(w)}$. Finally, independent repetitions give $\mathcal B(P^{\otimes T},Q^{\otimes T})=\mathcal B(P,Q)^T$, because the sum over the record sequence separates into $T$ identical sums. Substituting these facts into Eq.~\eqref{eq:app-bayes-error}, with $P=P_+$ and $Q=P_-$, gives
\begin{eqnarray}
\frac{1-\sqrt{1-\mathcal B_p^{2T}}}{2}
\le P_{\mathrm{err,opt}}(T)
\le\frac{\mathcal B_p^T}{2}
\le\frac12 e^{-TV_p/2}.
\label{eq:app-testing-sandwich}
\end{eqnarray}
Thus the lower bound applies to every decision rule on the full sequence, not only to an average-score rule. Eq.~\eqref{eq:upper-t} and Eq.~\eqref{eq:lower-t} then convert these error bounds into sufficient and necessary copy budgets.

%==============================================================================================================================
\section{Calculations for exchange estimation}\label{app:exchange-estimation}
%==============================================================================================================================

This appendix expands the normalization, concentration, and two-input testing steps in Theorem~\ref{thm:estimation}. We keep $m=d^{-1}$, $a=1-m^2$, and $g_p=h_p-m$ as in Sec.~\ref{sec:estimation}, and assume $V_p>0$.

\subsection{Twirl coefficients and score moments}

The bilateral twirl has the form $\cT(\hat{\rho})=A_\theta\hat{\mathds{1}}+B_\theta\hat{S}$. Since $\tr\hat{S}=d$ and $\hat{S}^2=\hat{\mathds{1}}$, its trace and exchange expectation give two linear equations:
\begin{eqnarray}
d^2A_\theta+dB_\theta=1,\quad
dA_\theta+d^2B_\theta=\theta,
\quad
A_\theta=\frac{d-\theta}{d(d^2-1)},\quad
B_\theta=\frac{d\theta-1}{d(d^2-1)}.
\label{eq:app-twirl-coefficients}
\end{eqnarray}
Substituting the definitions of $\hat{\rho}_\pm$ recovers Eq.~\eqref{eq:twirled}. The corresponding record density follows by combining the two sector densities $R_\pm=(1\pm h_p)/(1\pm m)$:
\begin{eqnarray}
f_\theta &=&\frac{(1+\theta)(1+h_p)(1-m)+(1-\theta)(1-h_p)(1+m)}{2a} \nonumber \\
	&=&\frac{1-mh_p+\theta(h_p-m)}{a} \nonumber \\
	&=& 1+\frac{\theta-m}{a}g_p.
\label{eq:app-density-expansion}
\end{eqnarray}
The reference average $\Exp_U$ is distinct from the average $\Exp_\theta$ over observed records. Using $P_\theta=Uf_\theta$ gives
\begin{eqnarray}
\Exp_\theta[g_p]
&=&\Exp_U[g_p]+\frac{\theta-m}{a}\Exp_U[g_p^2]
=\frac{\theta-m}{a}V_p,\nonumber\\
\Exp_\theta[g_p^2]
&=&\Exp_U[f_\theta g_p^2]\le4V_p.
\label{eq:app-score-moments}
\end{eqnarray}
For the second line, $-1\le h_p\le1$ and $0<m\le1/2$ imply $0\le R_+\le2$ and $0\le R_-\le4$, so their convex mixture obeys $0\le f_\theta\le4$.

For one record define $X=m+ag_p/V_p$. Its mean is $\theta$, and its variance satisfies $\Var_\theta(X)\le a^2\Exp_\theta[g_p^2]/V_p^2\le4/V_p$. Also $g_p\in[-1-m,1-m]$, so the range length of $X$ is at most $2a/V_p$. The mean lies within this range; therefore $\abs{X-\theta}\le2/V_p$. The range can be shorter for a particular resource, so equality is not assumed.

Bernstein's inequality for independent variables with variance at most $\sigma^2$ and centered magnitude at most $M$ bounds their sample-mean deviation by $2\exp[-T\eps^2/(2\sigma^2+2M\eps/3)]$. Here one may use $\sigma^2=4/V_p$ and $M=2/V_p$. For $0<\eps\le1$, the denominator obeys
\begin{eqnarray}
2\sigma^2+\frac{2M\eps}{3}
=\frac{8+4\eps/3}{V_p}
\le\frac{28}{3V_p}.
\label{eq:app-bernstein-denominator}
\end{eqnarray}
This proves Eq.~\eqref{eq:estimation-tail}; in particular, $T\ge\lceil28\log(2/\delta)/(3V_p\eps^2)\rceil$ is a sufficient copy budget.

\subsection{The two-input lower bound}

Set $\theta_0=-2\eps$ and $\theta_1=2\eps$, with $0<\eps\le1/4$. Both correspond to allowed Werner mixtures. For $\abs{\theta}\le1/2$, the middle expression of Eq.~\eqref{eq:app-density-expansion} is affine in $h_p$. Its endpoint values are
\begin{eqnarray}
\left.f_\theta\right|_{h_p=1}=\frac{1+\theta}{1+m}\ge\frac13,
\quad
\left.f_\theta\right|_{h_p=-1}=\frac{1-\theta}{1-m}\ge\frac12.
\label{eq:app-density-floor}
\end{eqnarray}
Thus both testing distributions are strictly positive, with $f_{\theta_j}(w)\ge1/3$ for every record. Put $f_j=f_{\theta_j}$ and $P_j=Uf_j$. The relative-entropy calculation uses $\log x\le x-1$ and the identity
\begin{eqnarray}
f_1\left(\frac{f_1}{f_0}-1\right)
=\frac{(f_1-f_0)^2}{f_0}+(f_1-f_0).
\label{eq:app-kl-cancellation}
\end{eqnarray}
The final term has zero $U$-average because both densities are normalized. Since $f_1-f_0=4\eps g_p/a$, this yields
\begin{eqnarray}
\Dkl(P_1\Vert P_0)
&\le&\Exp_U\left[\frac{(f_1-f_0)^2}{f_0}\right]
\le\frac{48\eps^2V_p}{a^2}
\le\frac{256}{3}\eps^2V_p,
\label{eq:app-kl-bound}
\end{eqnarray}
where $a\ge3/4$ was used last.

To convert this bound into a required number of copies, define the affinity $\mathcal B(P,Q)=\sum_w\sqrt{P(w)Q(w)}$. Jensen's inequality gives
\begin{eqnarray}
\mathcal B(P,Q)
=\Exp_P\left[\exp\left(-\frac12\log\frac{P}{Q}\right)\right]
\ge\exp\left[-\frac12\Dkl(P\Vert Q)\right].
\label{eq:app-affinity-kl}
\end{eqnarray}
The lower testing bound derived in Appendix~\ref{app:statistical-calculations}, together with $1-\sqrt{1-x}\ge x/2$ for $0\le x\le1$, implies $P_{\mathrm{err,opt}}\ge\mathcal B(P,Q)^2/4$. For independent records the relative entropy adds, giving
\begin{eqnarray}
P_{\mathrm{err,opt}}^{(T)}
\ge\frac14\exp\left[-T\Dkl(P_1\Vert P_0)\right]
\ge\frac14\exp\left[-\frac{256}{3}TV_p\eps^2\right].
\label{eq:app-estimation-testing}
\end{eqnarray}
An estimate within $\eps$ of $\theta_0$ lies in $[-3\eps,-\eps]$, whereas one within $\eps$ of $\theta_1$ lies in $[\eps,3\eps]$. Its sign therefore distinguishes the two inputs whenever estimation succeeds. A uniform failure guarantee of $\delta$ implies $P_{\mathrm{err,opt}}^{(T)}\le\delta$, and rearranging Eq.~\eqref{eq:app-estimation-testing} gives Eq.~\eqref{eq:estimation-lower}. Both input mixtures are invariant under each bilateral unitary, and the unused local Bell label is independent of the hypothesis. Keeping these additional records cannot weaken this lower bound.

\bibliographystyle{apsrev4-2}
%\bibliography{refs_Distrib-QC}


\end{document}